\documentclass[sigconf,screen]{acmart}
\AtBeginDocument{%
  }

\setcopyright{none}
\copyrightyear{2027}
\acmYear{2027}
\acmDOI{XXXXXXX.XXXXXXX}

\usepackage{amsmath,amsfonts}
\usepackage{graphicx}
\usepackage{wrapfig}
\usepackage{textcomp}
\usepackage{xcolor}
\usepackage{colortbl}
\newcommand{\lossA}{\cellcolor{red!14}}
\newcommand{\lossB}{\cellcolor{red!38}}
\makeatletter
\newcommand{\baserow}{\noalign{{\color{black!13}\hrule \@height\dimexpr\ht\@arstrutbox+\dp\@arstrutbox\relax}%
  \nobreak\vskip-\dimexpr\ht\@arstrutbox+\dp\@arstrutbox\relax}}
\makeatother
\usepackage{tikz}
\usepackage{pifont}
\usepackage{ctable}
\usepackage{multirow}
\usepackage{algorithm}
\usepackage{algpseudocode}
\usepackage{xspace}
\usepackage{bm}
\usepackage{soul}
\usepackage{annotate-equations}
\numberwithin{equation}{section}

\definecolor{color_1}{HTML}{009E73}
\definecolor{color_2}{HTML}{D55E00}
\definecolor{color_3}{HTML}{0072B2}
\definecolor{color_4}{HTML}{000000}
\definecolor{color_5}{HTML}{E69F00}
\definecolor{color_6}{HTML}{CC79A7}
\colorlet{soul_1}{color_1!20}
\colorlet{soul_2}{color_2!20}
\colorlet{soul_3}{color_3!20}
\colorlet{soul_4}{color_4!20}
\colorlet{soul_5}{color_5!20}
\colorlet{soul_6}{color_6!20}

\newcommand{\tweakedsim}{\raise.17ex\hbox{$\scriptstyle\mathtt{\sim}$}}
\newcommand{\tech}{\textsc{CacheSplice}\xspace}
\newcommand{\insight}[2][]{\par\vspace{0.06in}\noindent\fcolorbox{black!60}{black!6}{\parbox{\dimexpr\columnwidth-2\fboxsep-2\fboxrule\relax}{\textbf{Insight\if\relax\detokenize{#1}\relax\else~#1\fi.} \emph{#2}}}\par\vspace{0.06in}}

\begin{document}

\title{\tech: An Efficient Self-Speculative System for Long-Context Large Language Model Inference}

\author{Cunyang Wei}
\email{cunyang@umd.edu}
\affiliation{%
  \department{Department of Computer Science}
  \institution{University of Maryland}
  \city{College Park}
  \state{Maryland}
  \country{USA}
}

\author{Prajwal Singhania}
\email{prajwal@umd.edu}
\affiliation{%
  \department{Department of Computer Science}
  \institution{University of Maryland}
  \city{College Park}
  \state{Maryland}
  \country{USA}
}

\author{Abhinav Bhatele}
\email{bhatele@cs.umd.edu}
\affiliation{%
  \department{Department of Computer Science}
  \institution{University of Maryland}
  \city{College Park}
  \state{Maryland}
  \country{USA}
}

\author{Yafan Huang}
\email{yafan@umd.edu}
\affiliation{%
  \department{Department of Computer Science}
  \institution{University of Maryland}
  \city{College Park}
  \state{Maryland}
  \country{USA}
}

\begin{abstract}
Large language models (LLMs) are increasingly used in long-context applications, 
such as code understanding, document analysis, and agents. In long-context inference, 
the key-value (KV) cache becomes the bottleneck of both GPU memory and decoding 
speed. Existing optimizations for long-context inference cannot achieve low GPU 
memory, high speed, and high accuracy at the same time. We present \tech, an
efficient self-speculative inference system that tackles these challenges.
We introduce an efficient KV representation that keeps a low-bit KV cache in GPU
memory for drafting and offloads the residual bits to host memory. To preserve the 
accuracy with little data movement, we propose mixed-precision verification,
which splices the residual bits back for only the important entries and uses the
low-bit KV cache for the rest of the context. We further develop efficient attention 
kernels that compute directly on the low-bit KV cache, and adapt the configuration 
to the model, hardware, and workload. We evaluate \tech on A100 systems, where it 
reduces the KV cache in GPU memory by up to 5.5$\times$ and improves the decoding 
throughput by up to 3.3$\times$ over vLLM, while matching the accuracy of full-precision inference.

\end{abstract}

\maketitle

\section{Introduction}
\label{sec:intro}

Large language models (LLMs) have shown remarkable capabilities in many
domains~\cite{vaswani2017attention, grattafiori2024llama3}. As their
capabilities improve, more and more applications require inference over very
long contexts, such as repository-level code
understanding~\cite{jimenez2024swebench}, long-document
analysis~\cite{bai2024longbench}, and LLM agents~\cite{yao2023react}.
Long contexts are also critical to scientific agents~\cite{boiko2023autonomous,
chintalapati2026condensation}, which accumulate documents, code, and
experimental results in their context over many steps.
Long-context inference raises new challenges for LLM serving systems.

LLM inference relies on the key-value (KV) cache, which stores the keys and values of all previous tokens to avoid recomputing them for every new token~\cite{pope2023efficiently, li2025kvsurvey}.
The KV cache grows linearly with the context length and the batch size, and attention has to read all of it for every generated token.
It is therefore critical to both GPU memory and decoding speed.
For example, a single 128K-token request of Llama-3.1-8B~\cite{grattafiori2024llama3} needs 16~GB for its KV cache, which exceeds the size of the model weights, and spends more than half of its decoding time on attention.
As a result, vLLM~\cite{kwon2023vllm} can serve only one such request at a time on an A100 40~GB GPU.
This motivates us to reduce the GPU memory usage and accelerate long-context decoding, while preserving full-precision accuracy.

However, these goals conflict with each other.
Decoding is bound by the memory bandwidth, so high speed requires keeping the KV cache in GPU memory, which limits the number of requests that a GPU can serve.
To save GPU memory, the KV cache can be offloaded to host memory, but the CPU-GPU bandwidth is much lower than that of the GPU memory, and fetching the KV cache for every token inevitably slows down decoding.
Compressing the KV cache or dropping a part of it avoids this data movement, but it hurts the accuracy, since every generated token attends to the whole context and every key and value can affect the output.
Moreover, a compressed KV cache is not automatically a faster one.
If it has to be decompressed before the attention, the memory traffic is not reduced, and an attention kernel that computes directly on the compressed data is therefore necessary.
Finally, the best balance among these goals varies with the hardware, the model, and the batch size, so a framework has to be adaptive.

Existing inference optimizations therefore sacrifice at least one of these goals.
KV cache compression~\cite{liu2024kivi, zhang2023h2o} reduces the GPU memory at the cost of accuracy.
Offloading~\cite{sheng2023flexgen, lee2024infinigen} moves the KV cache to host memory, but it is limited by the CPU-GPU bandwidth.
In contrast, speculative decoding~\cite{leviathan2023fast, li2025eagle3}, which is supported by mainstream inference engines such as vLLM~\cite{kwon2023vllm}, keeps the accuracy, but it does not reduce the memory footprint, and its speedup is limited on long contexts.
Self-speculative decoding~\cite{zhang2024draftverify, tiwari2025quantspec} further removes the draft model, but the KV cache for verification still stays in GPU memory.
In summary, none of the existing methods achieves low GPU memory usage, high accuracy, and high speed at the same time.
These gaps motivate us to rethink how the KV cache is stored and used in long-context inference.

In this paper, we present \tech, an efficient self-speculative inference system for long-context LLM serving that reduces the GPU memory and accelerates decoding with near-lossless accuracy.
Our key idea is to share one KV cache between drafting and verification at different precisions.
Specifically, we introduce \textit{Dual-Phase Quantization} to keep a low-bit KV cache in GPU memory and offload the residual bits to host memory.
\tech drafts tokens on the low-bit KV cache with the target model itself, and \emph{splices} the residual bits back for verification.
We thus need neither a draft model nor an extra KV cache.
To overcome the limited CPU-GPU bandwidth, we propose \textit{Sparse Verification}, which splices only the important entries and uses the low-bit KV cache for the rest.
We derive a bound on its first-order error, and show that it preserves the accuracy of full-precision inference with very little data movement.
To make the low-bit KV cache fast on GPUs, we further design attention kernels that compute directly on the packed bits.
Finally, \tech overlaps the data movement with drafting, and adapts the configuration to the hardware, model, and batch size.

We evaluate \tech on A100 systems, where it substantially reduces the
GPU memory and outperforms state-of-the-art inference engines in decoding
throughput, while matching the accuracy of full-precision inference.

Our key contributions are summarized as follows:
\begin{itemize}
\item We present \tech, an efficient self-speculative system for long-context inference that aims to achieve low GPU memory, high accuracy, and high speed together.
\item We introduce an efficient KV representation and a verification method for self-speculative decoding.
We keep only 2 or 4 bits of each key and value in GPU memory for drafting, and offload the residual bits to host memory.
For verification, we splice these bits back for only the important entries and use the low-bit KV cache for the rest, with a bounded first-order error and very little data movement.
\item We design efficient attention kernels and runtime optimizations.
Our kernels compute directly on the packed low-bit KV cache.
We also overlap data movement and adapt the configuration to the hardware, model, and batch size.
\item We evaluate \tech on A100 GPUs.
\tech reduces the KV cache in GPU memory by up to 5.5$\times$ and improves the decoding throughput by up to 3.3$\times$ over vLLM, while matching the accuracy of full-precision inference on long-context benchmarks.
\end{itemize}

\section{Understanding Long-Context Inference: Bottlenecks, Limitations, and Key Insights}
\label{sec:bg}
\definecolor{ratinggood}{HTML}{1E9E50}
\definecolor{ratingpart}{HTML}{E69F00}
\definecolor{ratingpoor}{HTML}{D62728}
\DeclareRobustCommand{\rgood}{\textcolor{ratinggood}{\ding{51}}}
\DeclareRobustCommand{\rpoor}{\textcolor{ratingpoor}{\ding{55}}}
\DeclareRobustCommand{\rpart}{\tikz[baseline=-0.62ex]{\draw[ratingpart,line width=0.6pt] (0,0) circle (0.68ex);%
  \fill[ratingpart] (0,0.68ex) arc (90:270:0.68ex) -- cycle;}}

In this section, we first break down GPU memory and decoding time to understand the bottleneck in long-context inference. 
We then examine the limitations existing inference optimizations.
Finally, we derive several key insights that guide the design of \tech.

\subsection{The Bottlenecks in Long-Context Inference}
\label{sec:bg:bytes}

\begin{figure}[h]
  \centering
  \includegraphics[width=\columnwidth]{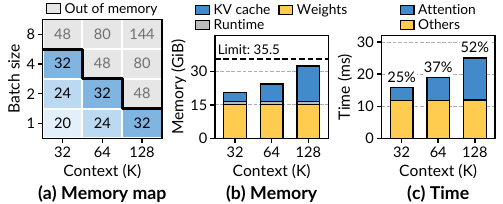}
  \vspace{-7mm}
  \caption{Llama-3.1-8B (BF16) with vLLM on an A100 40~GB GPU. (a) GPU memory (GB) across context lengths and batch sizes. (b) Breakdown of GPU memory usage for a single request. (c) Decoding time per token of a single request, where the percentages are the share of the attention.}
  \label{fig:motiv}
\end{figure}

In long-context applications, such as coding agents~\cite{jimenez2024swebench} and document analysis~\cite{bai2024longbench}, a single request can contain tens of thousands of tokens. 
As the requests become longer, each of them takes more GPU memory, hence reducing the maximum batching size under a fixed memory budget.
This directly limits the throughput, since inference engines~\cite{kwon2023vllm,zheng2024sglang} rely on batching to decode many requests concurrently. 
To quantify this effect, we run Llama-3.1-8B~\cite{grattafiori2024llama3} in BF16 with vLLM on one A100 40~GB GPU. Figure~\ref{fig:motiv}(a) shows the GPU memory that vLLM needs for each context length and batch size. With its default memory limit, vLLM can serve four requests at the same time at 32K tokens, but only a single request at 128K tokens. Additionally, the decoding throughput decreases accordingly, from 159 to 40 tokens per second. A larger GPU does not solve this problem. 
Even with 80~GB of GPU memory, vLLM can serve only three requests at 128K tokens, limiting concurrency. 

To identify the bottleneck, we profile GPU memory and decoding time of a single request.
Figure~\ref{fig:motiv}(b) shows the breakdown of GPU memory usage. 
While the size of the model weights is fixed, KV cache stores the keys and values of all previous tokens in every layer, so its size grows linearly with the context length. 
For example, increasing the context length from 32K to 128K raises the KV cache size per request from 4~GB to 16~GB, exceeding the size of the model weights.
Two 128K-token requests therefore require 32~GB for KV cache alone, leaving insufficient space for the model weights on the 40~GB GPU.
Meanwhile, the KV cache also slows down decoding, as shown in Figure~\ref{fig:motiv}(c). 
To generate one token, the attention of every layer has to read the whole KV cache,  so the attention time grows with the context length as well. 
As a result, attention increases from 25\% at 32K tokens to more than half of the decoding time at 128K tokens. 
\textit{\textbf{The KV cache is a dual bottleneck in long-context
inference: its memory footprint limits context length and batch size,
while its memory traffic limits decoding speed.}}

\subsection{Limitations of Existing Optimizations}
\label{sec:bg:landscape}
Existing long-context inference optimizations address the KV cache bottlenecks
but face trade-offs across three dimensions: 1)~\emph{accuracy}, compared with
full-precision inference; 2)~\emph{GPU memory} per request; and 3)~\emph{speed},
i.e., the decoding throughput. We examine these limitations below and summarize
them in Table~\ref{tab:landscape}~\footnote{We acknowledge that some methods may
fit into several categories and that our discussion does not cover every
approach. For example, VeriCache~\cite{yao2026vericache} combines compression,
offloading, and speculative decoding, while CPU-side
attention~\cite{jiang2024neo} is not listed separately. We use this grouping to
focus on the identified two bottlenecks in Section~\ref{sec:bg:bytes}: reducing
GPU memory usage and accelerating decoding speed.}.

\begin{table}[h]
  \caption{Summary of existing long-context inference optimizations
  (\rgood~good, \rpart~partial, \rpoor~poor). Bold names denote representative systems; other citations indicate related work.}
  \label{tab:landscape}
  \vspace{-3mm}
  \centering
  \footnotesize
  \setlength{\tabcolsep}{2pt}
  \renewcommand{\arraystretch}{1.15}

  \resizebox{\columnwidth}{!}{%
    \begin{tabular}{@{}ll
      *{3}{>{\centering\arraybackslash}m{0.13\columnwidth}}@{}}
      \toprule
      \textbf{Method} &
      \textbf{Examples} &
      \textbf{Accuracy} &
      \textbf{Memory} &
      \textbf{Speed} \\
      \midrule

      Standard inference &
      \textbf{vLLM}~\cite{kwon2023vllm};
      \cite{zheng2024sglang} &
      \rgood & \rpoor & \rpoor \\

      KV cache quantization &
      \textbf{KIVI}~\cite{liu2024kivi};
      \cite{hooper2024kvquant,du2025bitdecoding} &
      \rpart & \rgood & \rpart \\

      Token eviction/selection &
      \textbf{H2O}~\cite{zhang2023h2o},
      \textbf{Quest}~\cite{tang2024quest};
      \cite{li2024snapkv} &
      \rpoor & \rpart & \rgood \\

      Offloading &
      \textbf{FlexGen}~\cite{sheng2023flexgen};
      \cite{luo2025headinfer} &
      \rgood & \rgood & \rpoor \\

      Offloading + selection &
      \textbf{InfiniGen}~\cite{lee2024infinigen} &
      \rpoor & \rgood & \rpart \\

      Speculative decoding &
      \textbf{EAGLE-3}~\cite{li2025eagle3};
      \cite{leviathan2023fast} &
      \rgood & \rpoor & \rpart \\

      Self-speculation &
      \textbf{QuantSpec}~\cite{tiwari2025quantspec};
      \cite{sun2024triforce,sadhukhan2025magicdec,zhao2025sparsespec} &
      \rgood & \rpart & \rgood \\

      Speculation + offloading &
      \textbf{VeriCache}~\cite{yao2026vericache};
      \cite{li2026specstream} &
      \rgood & \rgood & \rpart \\

      Low-bit + refinement &
      \textbf{JetFire}~\cite{yu2026jetfire};
      \cite{jie2025specache} &
      \rpart & \rgood & \rpoor \\

      \midrule
      \textbf{Our work} &
      \textbf{\tech} &
      \rgood & \rgood & \rgood \\
      \bottomrule
    \end{tabular}%
  }
\end{table}

\begin{figure}[h]
  \centering
  \includegraphics[width=\columnwidth]{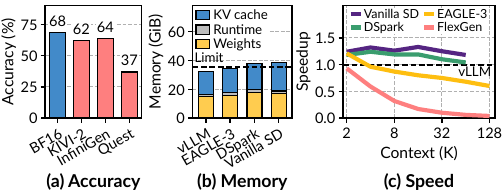}
  \vspace{-7mm}
  \caption{Limitations of existing methods (evaluated on Llama-3.1-8B, A100 GPU 40~GB). (a)
  Accuracy on RULER~\cite{hsieh2024ruler} at 128K tokens. 
  (b) GPU memory of a single request at 128K tokens. (c)
  Decoding speed of a single request relative to vLLM without speculation.
  Vanilla SD uses Llama-3.2-1B as the draft
  model, and DSpark uses the weights from~\cite{weifanjiang2026dspark}.}
  \label{fig:limits}
\end{figure}

\textbf{Reducing GPU memory usage.} To achieve this, some methods compress the
KV cache by quantizing the keys and values to fewer
bits~\cite{liu2024kivi,hooper2024kvquant,du2025bitdecoding}, or directly retain
only a subset of the tokens~\cite{zhang2023h2o,li2024snapkv}. However, there is
a clear trade-off between memory saving and accuracy. More aggressive lossy
compression potentially loses more context, and the lost information cannot be
recovered in subsequent decoding steps. 
This accuracy loss is evident with low-bit quantization: at 128K tokens,
KIVI-2~\cite{liu2024kivi} achieves 62\% accuracy on RULER, compared with 68\%
for BF16 inference (Figure~\ref{fig:limits}(a)). KV cache
offloading~\cite{sheng2023flexgen,luo2026directkv} avoids such accuracy loss by
keeping the full-precision KV cache in host memory. However, the whole KV cache
has to be read over the CPU-GPU link for every token, so the decoding speed is
limited by the CPU-GPU bandwidth (e.g., FlexGen~\cite{sheng2023flexgen} in
Figure~\ref{fig:limits}(c)). 
Selective fetching reduces this traffic by transferring only selected KV
entries. However, excluding the remaining entries from attention can again
reduce accuracy. For example, InfiniGen~\cite{lee2024infinigen} achieves 64\%
accuracy, below the 68\% BF16 baseline (Figure~\ref{fig:limits}(a)).
\textit{These approaches reduce GPU memory usage, but compression risks accuracy loss and offloading introduces CPU-GPU transfer overhead.}

\textbf{Accelerating decoding.} To this end, speculative
decoding~\cite{leviathan2023fast,chen2023accelerating} uses a lightweight draft
model to propose several tokens, and the target model then verifies them in a
single forward pass. Its acceptance and correction procedure preserves the
target model's output distribution, ensuring accuracy. However, speculative
decoding does not reduce KV cache of the target model. Instead, the draft model
adds its own weights and KV cache, so the GPU memory is even higher than that of
standard inference (see Figure~\ref{fig:limits}(b)). Recent methods such as
EAGLE frameworks~\cite{li2024eagle,li2024eagle2,li2025eagle3} need only a
lightweight draft head, but the target model's full KV cache still remains in
GPU memory. 
Moreover, the speedup is limited on long contexts, as shown by vanilla speculative decoding (Vanilla SD) and DSpark~\cite{cheng2026dspark} in 
Figure~\ref{fig:limits}(c).\footnote{The default attention kernel of vLLM on
A100 GPUs, FlashAttention-2~\cite{dao2023flashattention2}, does not parallelize
over the KV cache when several tokens are verified at once, which slows down the
verification. We therefore apply this
\href{https://github.com/vllm-project/flash-attention/pull/176}{\textcolor{ACMDarkBlue}{PR}} that fixes this problem.}
Both also run out of memory at 128K tokens. EAGLE-3~\cite{li2025eagle3} even
becomes slower than vLLM as the context grows, since few of its drafted tokens
are accepted~\cite{abramovich2026speedbench}.
\textit{Speculative decoding preserves accuracy, but it retains the target KV cache and its speedup is limited on long contexts.}

Since verification corrects draft errors, a natural idea is to draft with a
compressed KV cache and verify multiple tokens in one pass. This can mitigate
compression-induced accuracy loss while potentially accelerating decoding
through batched verification. Several self-speculative
methods~\cite{sun2024triforce,sadhukhan2025magicdec,tiwari2025quantspec,zhao2025sparsespec}
follow this idea, with both drafting and verification executed at different
precisions of KV cache with the same model. Other self-speculative
methods~\cite{zhang2024draftverify,elhoushi2024layerskip} further reduce
drafting cost by skipping selected model layers. However, keeping the
verification KV cache in GPU memory leaves a substantial memory footprint. To
reduce this footprint, methods such as VeriCache~\cite{yao2026vericache} and
SpecStream~\cite{li2026specstream} offload the verification cache to host
memory. Verification must then access the offloaded KV data over the CPU-GPU
link. As more requests are batched, their transfers compete for the same link
bandwidth, which can limit throughput. 
An alternative is to keep a low-bit KV cache on the GPU for approximation and then use selected full-precision KV entries
from host memory~\cite{jie2025specache,yu2026jetfire} for correction. This reduces excessive high-precision KV cache access from host memory. 
But such attention refinement (i.e., approximate-then-correct) is required at every step in the decoding loop, inevitably increasing computation and data movement overhead. 
As shown in Table~\ref{tab:landscape}, most existing
methods perform well in only one or two dimensions. \textit{Achieving high
accuracy, low GPU memory usage, and fast decoding together remains challenging
because verification or refinement still incurs storage and transfer costs.}
Moreover, compact KV storage does not automatically translate into faster
decoding, because unpacking and dequantization can offset the savings in memory
traffic~\cite{du2025bitdecoding}. These limitations motivate rethinking how the
KV cache should be stored and accessed for long-context inference.

\subsection{Key Insights}
\label{sec:bg:insights}

The limitations above motivate the following three key insights:

KV cache compression can reduce accuracy when the compressed cache is used for standalone inference. 
In self-speculative decoding, drafting and verification can use different KV cache representations~\cite{sun2024triforce,sadhukhan2025magicdec,tiwari2025quantspec,zhao2025sparsespec}. 
Drafting can use an aggressively compressed low-bit KV cache, while additional precision is needed only for verification.
Consequently, the low-bit cache can remain in GPU memory, saving memory footprint, while the additional KV information resides in host memory until verification requires it~\cite{yao2026vericache}.
\textbf{\textit{Insight 1: The precision needed for verification does not have to be maintained in the GPU-resident draft cache.}}

Yet, keeping high-precision KV in host memory introduces transfer overhead during verification, but must every entry be fetched at high precision?
On the one hand, attention often concentrates on a small subset of tokens~\cite{tang2024quest,lee2026dustin}, making these entries natural candidates for refinement~\cite{yu2026jetfire}. 
On the other hand, the remaining tokens still contribute to attention and should not simply be discarded. 
Verification can retain an approximation of these contributions using the low-bit KV cache already resident for drafting (\textit{Insight 1}), without additional fetching.
\textbf{\textit{Insight 2: With the full context represented at low precision, attention sparsity offers an opportunity to reduce high-precision KV transfers cost.}}

Moreover, the low-bit KV cache retained for drafting offers an opportunity to accelerate attention, since each draft step reads fewer bytes from GPU memory. 
However, using this cache with half-precision attention kernels requires unpacking and dequantization, which introduce overhead. 
If the converted KV is also written back to GPU memory before attention, the additional writes and reads further reduce the bandwidth savings. 
A smaller cache therefore does not necessarily produce a faster draft step.
\textbf{\textit{Insight 3: Efficient attention kernels should be proposed to translate the reduced memory traffic of low-bit KV into faster decoding.}}

\section{\tech: An Efficient Self-Speculative System for Long-Context LLM Inference}
\label{sec:method}

In this work, we propose \tech, an efficient inference system optimized for long-context generation.
Following the principle of self-speculative decoding~\cite{tiwari2025quantspec,sun2024triforce,sadhukhan2025magicdec,zhao2025sparsespec}, \tech uses the same model but KV caches at two different precisions for drafting and verification.
While the low-bit KV base is kept in GPU memory, complementary
residuals are stored in host memory for verification.
This design significantly reduces the GPU memory footprint compared with vanilla speculative decoding, which stores not only two models but also two KV caches (from \textit{Insight 1}).
When retrieving high-precision residuals, \tech avoids high data movement costs by exploiting attention sparsity (from \textit{Insight 2}).
This attention sparsity is identified directly during draft inference.
Moreover, with optimized attention kernels and runtime configurations, \tech guarantees high decoding throughput (from \textit{Insight 3}), enhancing serving capability.

\begin{figure}[h]
  \centering
  \includegraphics[width=\columnwidth]{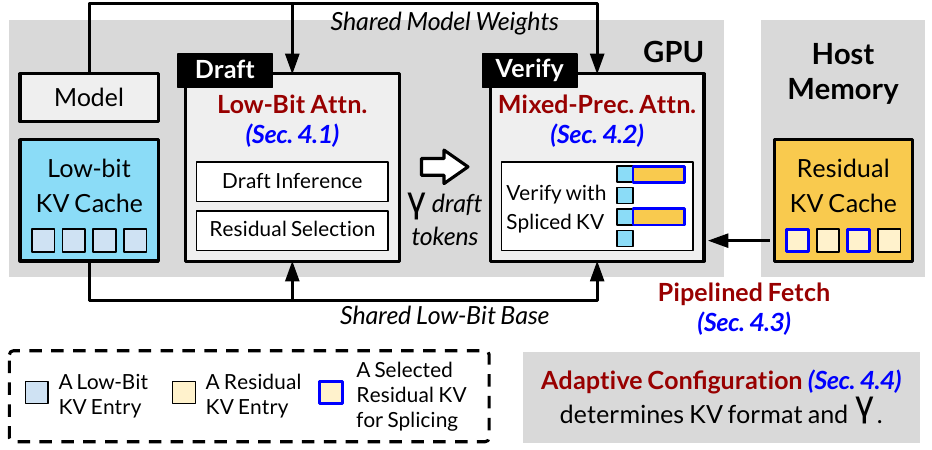}
  \vspace{-6mm}
  \caption{Overview of one self-speculative decoding draft-verify round in \tech, where drafting and verification share the same LLM weights and low-bit base KV.}
  \label{fig:overview}
\end{figure}

Figure~\ref{fig:overview} illustrates one draft-verify round in the decoding loop of \tech, following prefill and the construction of the low-bit and residual KV caches.
During drafting, \tech accelerates inference with the \textit{Low-Bit Draft Attention Kernel} (Section~\ref{sec:draft-kernel}), generating $\gamma$ draft tokens and selecting important historical KV entries for residual fetching.
During verification, \tech splices the selected residuals fetched from host memory with their corresponding GPU-resident low-bit KV entries.
The model then verifies the draft tokens in one batched forward pass, with unselected historical KV entries still contributing at base precision.
This stage is accelerated by the \textit{Mixed-Precision Verification Attention Kernel} (Section~\ref{sec:verify}).
To hide transfer latency, \tech uses \textit{Pipelined Fetch} (Section~\ref{sec:pipeline}) to overlap residual fetching with subsequent draft steps.
The draft length $\gamma$ and the KV precisions are determined by \textit{Adaptive Configuration} (Section~\ref{sec:adaptive}), based on the current workload (e.g., context length and batch size) and hardware characteristics (e.g., CPU--GPU bandwidth and GPU memory capacity).
Draft tokens are accepted consecutively until the first mismatch with verification.
At that position, the verifier's prediction replaces the rejected token, and all subsequent draft tokens are discarded.
The next round starts from the updated prefix.
In this section, we explain two basic designs of \tech: \textit{Dual-Phase Quantization} (Section~\ref{sec:split}) and \textit{Sparse Verification} (Section~\ref{sec:sparse}).

\subsection{Dual-Phase Quantization}
\label{sec:split}

Dual-Phase Quantization stores a low-precision KV cache (the \textit{Low-Bit KV Cache}) in GPU memory for drafting.
Its complementary residual bits (the \textit{Residual KV Cache}) are stored in host memory for verification.
During verification, the residual entries are spliced with their corresponding low-bit entries to recover higher precision.
We use residual bits rather than a full-precision KV copy, which would require more host memory and more CPU–GPU data movement during verification.
Inspired by QuantSpec~\cite{tiwari2025quantspec},
we represent both caches as complementary parts of the same integer representation.
While QuantSpec uses a fixed 4-bit KV cache for drafting, \tech further supports 2-bit drafting KV by tailoring the quantization grids and applying a Hadamard rotation to the values.

The two caches (low-bit base + residual: 2+6 or 4+4 bits) together represent each KV element with an 8-bit integer code.
For an element $x$, let $c$ denote its code and $\hat{x} = z + sc$ its
reconstructed value, where $s$ and $z$ are the quantization step and offset.
The upper $b_d$ bits, denoted by $c_d$, are stored in the low-bit KV cache,
while the lower $b_r$ bits, denoted by $c_r$, are stored in the residual KV cache:
\begin{equation}
c = 2^{b_r}c_d + c_r, \qquad b_d + b_r = 8.
\label{eq:split-code}
\end{equation}
Verification recovers $c$ by splicing both parts.
When we reconstruct $x$ using only $c_d$, we denote the result by $\hat{x}_d$.
Since drafting does not read $c_r$, we approximate it by the midpoint of its range:
\begin{equation}
\hat{x}_d = z + s\left(2^{b_r}c_d + \delta\right), \qquad
\delta = \frac{2^{b_r}-1}{2}.
\label{eq:draft-code}
\end{equation}
The accuracy of this low-bit reconstruction depends on the grid parameters
$s$ and $z$, which we choose separately for keys and values.

For keys, we use per-channel quantization and preserve the group extrema
in the low-bit reconstruction.
Large key magnitudes tend to concentrate in a few
channels~\cite{liu2024kivi,hooper2024kvquant}.
Within each layer and KV head, we therefore group key elements at the same
vector position across tokens, separating these large channels from the others.
Let $s_d$ denote the spacing between adjacent low-bit reconstruction levels.
For each group, we place the low-bit reconstruction levels evenly between
its minimum $m$ and maximum $M$:
\begin{equation}
s_d = \frac{M-m}{2^{b_d}-1}, \qquad
s = \frac{s_d}{2^{b_r}}, \qquad
z = m-\delta s.
\label{eq:key-grid}
\end{equation}
This gives $\hat{x}_d = m + s_d\,c_d$.
So $c_d=0$ and $c_d=2^{b_d}-1$ can represent group minimum $m$ and maximum $M$, respectively.

For values, we apply a Hadamard rotation before per-token quantization to improve the low-bit reconstruction.
Per-token grouping is commonly used for values~\cite{liu2024kivi,hooper2024kvquant,tiwari2025quantspec}.
However, a few large values can stretch the quantization range of a token.
Without rotation, 91\% of the values map to the two middle levels of a 2-bit quantizer in our Llama-3.1-8B measurements.
As a result, many differences among these values are lost.
We therefore multiply each value vector by a normalized Hadamard matrix $\mathbf{H}$~\cite{ashkboos2024quarot,tseng2024quipsharp}.
This spreads large components across channels.
We observe that the rotated values are approximately symmetric around zero, making them better suited to our symmetric quantization grid.
Let $a$ be the largest absolute value in the group.
We then use a symmetric grid with $s=a/128$ and $z=-a$.
Together, the key-grid design and value rotation increase the 2-bit draft acceptance rate from 88\% to 93\%.
The rotation requires no separate runtime operation.
Let $\mathbf{P}$ denote the attention-weight matrix and
$\mathbf{V}$ the value matrix.
Since $\mathbf{H}$ is orthogonal,
$\mathbf{P}\mathbf{V}=(\mathbf{P}\mathbf{V}\mathbf{H})\mathbf{H}^{\top}$.
We therefore fold $\mathbf{H}$ into the value projection and
$\mathbf{H}^{\top}$ into the output projection offline.

\begin{figure}[h]
  \centering
  \includegraphics[width=\columnwidth]{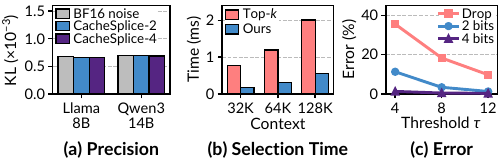}
  \vspace{-7mm}
  \caption{(a) KL divergence from BF16 with 8 bits at 32K tokens. The noise is
  measured between two BF16 runs with different chunk sizes in the prefill.
  (b) Selection time per draft step of a single request ($k = 512$). 
  (c) Relative error of the attention output when the unselected tokens
  are dropped or kept with 2 or 4 draft bits (Llama-3.1-8B, 32K tokens).}
  \label{fig:design-checks}
\end{figure}

\tech supports two KV formats, -2 and -4, that trade GPU memory usage for draft accuracy.
\tech-2 uses a 2-bit base and a 6-bit residual, while \tech-4 uses 4 bits for each.
Allocating more bits to the GPU-resident low-bit base increases memory usage but can improve draft accuracy and acceptance.
Both formats retain 8 bits in total for reconstruction.
At 32K tokens, their KL divergence from BF16 is comparable to BF16 numerical noise (Figure~\ref{fig:design-checks}(a)).
We measure this noise between two BF16 runs with different prefill chunk sizes.
This result supports using 8-bit reconstruction for spliced KV entries instead of retaining BF16 entries.
Section~\ref{sec:adaptive} will describe how \tech selects between the two formats based on the workload and hardware characteristics.

\subsection{Sparse Verification}
\label{sec:sparse}

Sparse Verification uses spliced KV for selected historical entries and low-bit KV for the rest to verify whether the draft tokens are accepted.
For each selected entry, \tech fetches its residual from the residual KV cache in host memory.
It then splices the residual with the corresponding entry in the GPU-resident low-bit KV cache to reconstruct 8-bit KV.
This keeps all historical tokens in attention and uses higher precision for important entries, as discussed in Section~\ref{sec:bg:insights}.
Fetching only selected residuals also reduces CPU–GPU data movement compared with transferring the full KV cache for verification~\cite{yao2026vericache}.
To select these entries, \tech reuses attention scores already computed during drafting.
Each draft query computes these scores over the historical context.
The Low-Bit Draft Attention Kernel (Section~\ref{sec:draft-kernel}) exposes them to the selection routine, avoiding repeated score computation.

We implement sparse verification in three steps.
Step-1: \textit{Selection} identifies candidates whose attention weights are at least a specified fraction of the largest weight for each draft query and query head.
This fraction is calibrated per model, and the comparison uses pre-softmax scores.
At each draft step, \tech selects up to $k$ highest-scoring threshold candidates not yet fetched this round.
This reduces selection overhead and CPU-GPU transfers while prioritizing important entries.
Figure~\ref{fig:design-checks}(b) shows that this selection takes less than one third of the time of direct top-$k$ over the full context.
Step-2: \textit{Fetching} transfers each selected residual only once per round and retains it across $\gamma$ draft steps.
Step-3: \textit{Splicing} uses the accumulated selection for all verification queries.
This includes the last verification query, which has no corresponding draft scores.

\textbf{Error analysis.} Why can sparse verification remain accurate without fetching every residual?
For a fixed query and head, we compare it with a reference that reconstructs all historical KV at 8 bits and keeps the same recent window.
Their KV inputs differ only at the historical entries left unselected after the round, denoted by $\mathcal{U}$.
To express their effect using draft information, let $p_i^{(d)}$ and $\mathbf{v}_i^{(d)}$ be token $i$'s draft attention weight and value, with draft output $\mathbf{o}_d=\sum_i p_i^{(d)}\mathbf{v}_i^{(d)}$.
Splicing entry $i$ changes its pre-softmax score by $\epsilon_i$ and its value by $\boldsymbol{\eta}_i$.
Expanding both outputs around the draft state cancels the selected entries' linear terms, leaving the first-order error, reference minus verification:
\begin{equation}
\Delta\mathbf{o}_{\mathrm{lin}}=\sum_{i\in\mathcal{U}}p_i^{(d)}\left[\epsilon_i\left(\mathbf{v}_i^{(d)}-\mathbf{o}_d\right)+\boldsymbol{\eta}_i\right].
\label{eq:err-first}
\end{equation}
To bound their effect, we model the bracketed terms as zero-mean and uncorrelated across tokens, conditioned on the draft state and selection.
Let $\sigma^2$ bound their expected squared norms.
The cross-token terms vanish in expectation, and $\sum_{i\in\mathcal{U}}p_i^{(d)}\le1$ gives
\begin{equation}
\mathbb{E}\|\Delta\mathbf{o}_{\mathrm{lin}}\|_2^2\le\sigma^2\sum_{i\in\mathcal{U}}\left(p_i^{(d)}\right)^2\le\sigma^2\max_{i\in\mathcal{U}}p_i^{(d)}.
\label{eq:err-bound}
\end{equation}
We take the maximum as zero when $\mathcal{U}$ is empty.
Our threshold selects $p_i^{(d)}\ge e^{-\tau}p_{\max}^{(d)}$, where $\tau\ge0$ and $p_{\max}^{(d)}=\max_i p_i^{(d)}$.
If all candidates for this query are spliced, every unselected weight falls below the cutoff, giving a mean-square error bound of $\sigma^2e^{-\tau}p_{\max}^{(d)}$.
For a fixed $\sigma$, increasing $\tau$ tightens this bound as long as all candidates are retained.
If the budget is exceeded, the $k$ retained candidates each have weight at least as large as any unselected entry.
Since all weights sum to one, every unselected weight is at most $1/(k+1)$, giving a mean-square error bound of $\sigma^2/(k+1)$.
This budget bound also requires selection for the same query.
For the last query's reused selection, Equation~\ref{eq:err-bound} uses the actual unselected weights.
The bound covers only first-order error under the stated model, excluding higher-order effects and query changes.
Existing work~\cite{yu2026jetfire} recomputes attention only within the top-$k$ set at full precision.
The set's total weight and the weights of unselected tokens still come from the low-precision pass.
In contrast, \tech recomputes attention over the entire context using mixed-precision KV.
Through global softmax normalization, splicing can update the attention weights of both selected and unselected tokens, so the first-order error of the selected entries is fully removed.

Figure~\ref{fig:design-checks}(c) illustrates the benefit of retaining low-bit entries on Llama-3.1-8B at 32K tokens.
At $\tau=4$, dropping unselected entries produces about 36\% relative attention-output error, compared with about 11\% when their 2-bit KV entries are retained.
As $\tau$ increases to 12, the 2-bit error falls to about 1\%, while dropping entries still produces about 10\% error.
The 4-bit format maintains lower error across all three thresholds.
These results illustrate how selective splicing and retaining the remaining low-bit contributions work together to preserve attention accuracy.

\section{\tech: Attention Kernels and Runtime Optimization}
\label{sec:detail}

In this section, we present the attention kernels of \tech for drafting (Section~\ref{sec:draft-kernel}) and verification (Section~\ref{sec:verify}), followed by two runtime optimizations, \textit{Pipelined Fetch} (Section~\ref{sec:pipeline}) and \textit{Adaptive Configuration} (Section~\ref{sec:adaptive}).

\subsection{Low-Bit Draft Attention Kernel}
\label{sec:draft-kernel}

The \textit{Low-Bit Draft Attention Kernel} computes attention directly on the packed 2-bit or 4-bit KV cache in GPU memory.
Draft attention runs at every layer of every draft step, which puts it on the critical path of decoding.
Since the tensor cores require half-precision operands, the kernel unpacks the codes directly in the registers rather than writing a converted KV cache back to GPU memory, which would add extra memory traffic.
Unlike prior low-bit kernels~\cite{du2025bitdecoding}, where the low-bit KV cache alone determines the output, our low-bit KV cache has to serve both drafting and verification.
The kernel therefore also exposes its pre-softmax scores, which Sparse Verification uses to select the entries for splicing (Section~\ref{sec:sparse}).
Inspired by BitDecoding~\cite{du2025bitdecoding}, we pack the codes in the order in which the tensor cores consume them.
\tech further transposes the attention products to match the few query heads of a decode step, and folds dequantization out of the tensor-core computation.

In a decode step with grouped-query attention, $G$ query heads share one KV head, leaving each KV head with only $G$ query rows but thousands of tokens.
Each \texttt{mma.sync.m16n8k16} instruction of the tensor cores computes $\mathbf{C} \mathrel{+}= \mathbf{A}\mathbf{B}$ across a 32-thread warp for a $16 \times 16$ operand $\mathbf{A}$, a $16 \times 8$ operand $\mathbf{B}$, and a $16 \times 8$ accumulator $\mathbf{C}$.
Both the attention and the tensor cores are thus asymmetric.
Since the result of an instruction has 16 rows but only 8 columns, the few query heads fit its columns much better than its rows.
We therefore transpose the attention products and compute $\mathbf{S}^\top = \mathbf{K}\mathbf{Q}^\top$ for the scores and $\mathbf{O}^\top = \mathbf{V}^\top\mathbf{P}^\top$ for the output.

\begin{figure}[tb]
  \centering
  \includegraphics[width=\columnwidth]{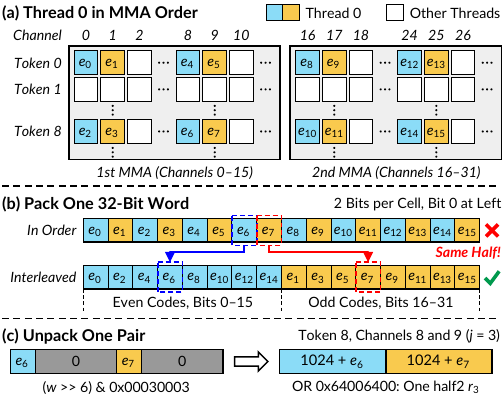}
  \vspace{-6mm}
  \caption{Fragment-ordered layout for thread 0. The example numbers
  the codes in the register order of MMA operand $\mathbf{A}$.
  Interleaving places $e_6$ and $e_7$ 16 bits apart.}
  \label{fig:layout}
\end{figure}

Because packing is a one-time cost whereas unpacking runs on every decode step, we arrange the low-bit KV cache at write time in a \emph{fragment-ordered (FO) layout} that matches the register mapping of \texttt{mma.sync.m16n8k16} (Figure~\ref{fig:layout}).
Taking the $16 \times 16$ operand $\mathbf{A}$ as an example, each thread holds 8 of its elements in its registers, which are called its \emph{fragment}.
For instance, the fragment of thread 0 consists of tokens 0 and 8 in channels 0, 1, 8, and 9 (Figure~\ref{fig:layout}(a)).
With 2-bit codes, a fragment takes only 16 bits.
To make full use of a 32-bit register, we therefore pack the fragments of two consecutive MMA instructions into one 32-bit word $w$.

The order of the 16 codes $e_0, \dots, e_{15}$ inside this word determines how efficiently they are converted to half precision.
The tensor cores take their operands in the \texttt{half2} format, which packs two half-precision numbers into one 32-bit register.
Two neighboring codes, e.g., $e_6$ and $e_7$, form such a pair and thus have to end up in different halves of the register.
If the codes are stored in consecutive order, however, both of them fall into the same half, and they have to be unpacked and then moved to their halves separately (Figure~\ref{fig:layout}(b)).
We therefore interleave the codes, with the even elements in the lower 16 bits and the odd elements in the upper 16 bits.
The two codes of each pair are then already 16 bits apart, so that they could be unpacked together with bitwise operations:
\begin{equation}
r_j = \big( (w \gg 2j) \;\&\; \texttt{0x00030003} \big) \;|\; \texttt{0x64006400}, \quad j = 0, .., 7
\label{eq:unpack}
\end{equation}
The shift and the mask isolate the two codes of pair $j$, and the bitwise OR converts both of them to half precision at once (Figure~\ref{fig:layout}(c)).
This works because \texttt{0x6400} is the half-precision number 1024, whose lowest mantissa bit has a weight of exactly one.
Writing a code $e$ into its lowest bits thus gives exactly $1024 + e$, without any integer-to-float instruction.

The registers now hold $1024 + e$ rather than the dequantized keys.
Instead of correcting every code, which would add extra instructions for each element, we fold dequantization into the query and a bias.
This is possible because all 128 tokens in a group share the same minimum $m_\ell$ and low-bit step $s_{d,\ell}$ in channel $\ell$ (Equation~\ref{eq:key-grid}).
With the scaled query $q'_\ell = s_{d,\ell}\, q_\ell$, the score of token $i$ with the low-bit codes $e_{i,\ell}$ becomes
\begin{equation}
\begin{aligned}
\mathbf{q} \cdot \hat{\mathbf{k}}_i
 &= \sum_{\ell} q_\ell\,(m_\ell + s_{d,\ell}\, e_{i,\ell}) \\
 &= \underbrace{\sum_{\ell} q'_\ell\,(1024 + e_{i,\ell})}_{\text{tensor cores}}
  + \underbrace{\sum_{\ell} q_\ell\, m_\ell - 1024 \sum_{\ell} q'_\ell}_{\text{bias } b} .
\end{aligned}
\label{eq:fold}
\end{equation}
In this way, the tensor cores compute directly on the unpacked registers, and dequantization reduces to scalar operations per group.
For values, we similarly fold the per-token step into the attention weights.
However, a score only sums over the channels of one token, whereas the attention output is a weighted sum of the values over thousands of tokens.
Keeping the offset of 1024 in this long sum would truncate contributions from tokens with small attention weights, so we subtract it before each MMA instruction.

\setlength{\columnsep}{10pt}
\begin{wrapfigure}[10]{r}{1.65in}
  \vspace{-\intextsep}
  \centering
  \includegraphics[width=1.55in]{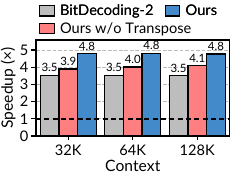}
  \vspace{-5mm}
  \caption{2-bit attention speedup over FA2 (Llama-3.1-8B).}
  \label{fig:draft-speedup}
\end{wrapfigure}
Figure~\ref{fig:draft-speedup} compares the attention computation of our kernel with FlashAttention-2 (FA2)~\cite{dao2023flashattention2} on half-precision KV cache and with BitDecoding on 2-bit KV cache.
Our kernel achieves a speedup of 4.8$\times$ for \tech-2 over FA2 and 1.36$\times$ over BitDecoding.
This demonstrates the efficiency of our kernel design.

\subsection{Mixed-Precision Verification Kernel}
\label{sec:verify}

The \textit{Mixed-Precision Verification Attention Kernel} computes attention over the spliced 8-bit entries and the remaining low-bit entries under a single softmax.
It splits the context into two disjoint passes: a \emph{dense pass} that scans the unselected tokens at base precision, and a \emph{sparse pass} that splices and computes the selected tokens at 8 bits.
The partial results of both passes are then merged into one attention output.

The two passes allow both precisions to coexist without modifying the low-bit KV cache.
Splicing the residuals into this cache in place would corrupt the state that later draft steps still rely on, while keeping a second copy would increase the memory footprint.
Moreover, branching on the precision of each token in a single pass would cause warp divergence and break the contiguous memory reads.
Since online softmax is associative~\cite{dao2023flashattention2}, the two passes can be computed independently and then merged into the same result as a single softmax over all tokens.

\begin{figure}[h]
  \centering
  \includegraphics[width=\columnwidth]{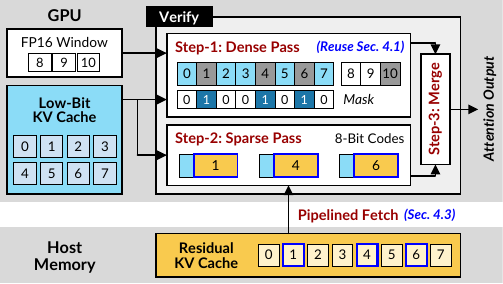}
  \caption{Two-pass verification for query 9 with selected tokens 1, 4, and 6.
  Tokens 8--10 are in the full-precision window.}
  \label{fig:verify-passes}
\end{figure}

We implement the verification kernel in three steps, as shown in Figure~\ref{fig:verify-passes}.
Step-1: \textit{Dense pass} computes attention over the low-bit KV cache and the full-precision window, excluding the selected tokens.
It reuses most of the draft kernel (Section~\ref{sec:draft-kernel}) and still scans all tokens sequentially, so that the memory reads stay contiguous.
The selected tokens are excluded with a mask, which sets their scores to $-\infty$ and thus gives them zero weight in the softmax.
For example, tokens 1, 4, and 6 in Figure~\ref{fig:verify-passes} are masked because they are left to the sparse pass.
We record the mask during selection with one byte per token for each KV head.
Since the dimension of a KV head is usually large (e.g., 128 in Llama-3.1-8B), this mask adds less than 2\% to the data that the dense pass reads.

Step-2: \textit{Sparse pass} only processes the selected tokens.
For each of these tokens, we extract its low-bit base from the low-bit KV cache and splice it with the fetched residual into an 8-bit code (Equation~\ref{eq:split-code}).
The codes are written to a small dedicated buffer that is reused across layers, and the attention is then computed directly on this buffer.
Since the number of selected tokens varies across KV heads, we distribute the tokens of each head evenly across its thread blocks to balance the load.

Step-3: \textit{Merge} rescales and adds up the partial results of both passes, as in online softmax.
Since the two passes do not depend on each other, we run them in parallel on two CUDA streams and merge their results once both finish.

\subsection{Pipelined Fetch}
\label{sec:pipeline}

\begin{figure}[H]
  \centering
  \includegraphics[width=\columnwidth]{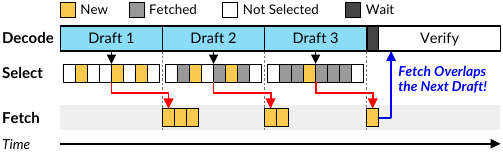}
  \caption{Pipelined residual fetch.}
  \label{fig:pipelined-fetch}
\end{figure}

\textit{Pipelined Fetch} overlaps residual fetching with drafting to hide the latency of the CPU-GPU link.
Although sparse verification needs the residuals of only a few tokens, they still have to cross this slow link before the verification.
If we fetch all of them after the last draft step, the GPU has to wait for the entire transfer.
\tech instead fetches the residuals of the newly selected tokens right after each draft step, while the next draft step is running (Figure~\ref{fig:pipelined-fetch}).

\begin{wrapfigure}[11]{r}{1.55in}
  \vspace{-\intextsep}
  \centering
  \includegraphics[width=1.55in]{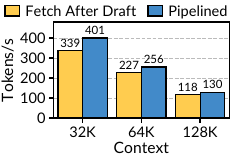}
  \vspace{-7mm}
  \caption{\tech-2 throughput with pipelined fetch (Llama-3.1-8B).}
  \label{fig:fetch-overlap}
\end{wrapfigure}
This overlap is effective because most of the selected tokens are known much earlier than the verification.
Every draft step already selects its own important tokens, and consecutive queries tend to attend to similar tokens.
The later draft steps thus add fewer and fewer new tokens, leaving only a small part of the residuals to be transferred after the last draft step.
Since the selected tokens are scattered across the context, fetching them requires random access to host memory.
To make this access efficient, we pack the residual KV cache token by token, so that each selected token requires only a single contiguous read.
A gather kernel on a separate GPU stream then copies only the tokens that have not been fetched in the current round, without blocking the next draft step.
Compared with fetching all tokens after drafting, this design improves the throughput of \tech-2 by 10--18\% (Figure~\ref{fig:fetch-overlap}).

\subsection{Adaptive Configuration}
\label{sec:adaptive}

\textit{Adaptive Configuration} selects the KV format and the draft length $\gamma$ that give the highest decoding throughput.
A fixed configuration is not sufficient, since the best choice varies with the model, the GPU, and the workload.
Before quantizing the KV cache, \tech therefore predicts the throughput of the candidate configurations with a performance model and selects the best one, together with the largest batch size that fits in GPU memory.
During decoding, it adapts $\gamma$ to the measured acceptance.

Let $b_d$ be the bit width of the low-bit KV cache, and $p$ the probability that a draft token is accepted.
A round with $\gamma$ draft steps produces $\sum_{i=0}^{\gamma} p^i$ tokens per request on average, and it takes $\gamma$ draft steps and one verification.
The throughput of a batch of $B$ requests is therefore
\begin{equation}
\mathrm{TP}(b_d, \gamma) = B \cdot \frac{1 - p^{\gamma+1}}{1 - p} \cdot \frac{1}{\gamma\, t_d + t_v(\gamma)} ,
\label{eq:tp}
\end{equation}
where $t_d$ is the time of a draft step and $t_v(\gamma)$ the time of a verification with $\gamma + 1$ queries.
A draft step consists of a part for the model weights and a part for the attention, which reads the low-bit KV cache of all requests:
\begin{equation}
t_d = t_w + \frac{B\,N\,a}{W_G(b_d)} \cdot \frac{b_d}{16} .
\label{eq:td}
\end{equation}
Here, $t_w$ is the time that the batch spends in the model weights, $N$ the context length, $a$ the size of the BF16 KV cache per token, and $W_G(b_d)$ the bandwidth at which the draft kernel reads the $b_d$-bit KV cache.

The KV format affects the throughput in three ways.
First, a smaller $b_d$ reduces the attention part of $t_d$ and $t_v$.
Second, the acceptance probability $p$ depends on $b_d$, and it is lower for \tech-2.
Third, $b_d$ limits the batch size $B$, because the low-bit KV cache of all requests has to fit in GPU memory:
\begin{equation}
M_w + B\,N\,a\,\frac{b_d}{16} + B\,M_{\mathrm{buf}} \;\le\; M_{\mathrm{GPU}} ,
\label{eq:mem}
\end{equation}
where $M_{\mathrm{GPU}}$ is the GPU memory, $M_w$ the size of the weights, and $M_{\mathrm{buf}}$ the full-precision window and the fetch buffer of one request.
The best KV format thus depends on the workload.
When the attention part dominates $t_d$, i.e., on long contexts and in multi-batches, \tech-2 gives the higher throughput.
When $t_w$ dominates, i.e., for a single request on shorter contexts, the acceptance rate is more important, and \tech-4 gives the higher throughput.

\begin{figure}[h]
  \centering
  \includegraphics[width=\columnwidth]{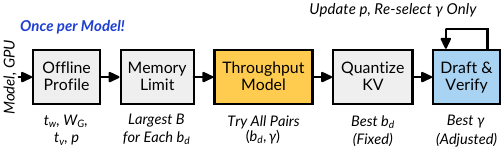}
  \vspace{-7mm}
  \caption{Adaptive configuration selection.}
  \label{fig:adaptive-choice}
\end{figure}

Figure~\ref{fig:adaptive-choice} shows how \tech selects the configuration with this model.
The inputs of the model, $t_w$, $W_G$, $t_v$, and $p$ of each format, are profiled once for a model and a GPU.
For each format, \tech first obtains the largest batch size from Equation~\ref{eq:mem}.
It then evaluates Equation~\ref{eq:tp} for the candidate values of $\gamma$ and takes the configuration with the highest predicted throughput.

At run time, \tech adapts $\gamma$ because the acceptance probability $p$ also depends on the prompt.
It measures the acceptance over the most recent 64 tokens of a request, updates $p$, and re-evaluates Equation~\ref{eq:tp}.
When the recent tokens are accepted at a high rate, it increases $\gamma$.

\section{Evaluation}
\label{sec:evaluation}
In this section, we first describe the experimental setup. We then compare the
accuracy of \tech with full-precision inference and with lossy methods.
Finally, we evaluate its decoding throughput and memory usage with other inference systems.

\subsection{Experimental Setup}
\label{sec:setup}

Our experiments were conducted on Perlmutter at NERSC~\cite{perlmutter}.
Each GPU node of Perlmutter has an AMD EPYC 7763 CPU with 256~GB of memory
and four NVIDIA A100 GPUs. The GPUs are connected to the CPU by PCIe~4.0 $\times$16,
with 32~GB/s bandwidth in each direction.
We use PyTorch~2.12, and compile our kernels with CUDA~13.2.

\subsubsection{Models and Benchmarks}
\label{sec:setup-models}

We evaluate three models, Llama-3.1-8B~\cite{grattafiori2024llama3},
Qwen3-14B~\cite{yang2025qwen3}, and Qwen3-30B-A3B~\cite{yang2025qwen3}. 
We report the accuracy of Llama-3.1-8B and Qwen3-14B,
and we discuss Qwen3-30B-A3B in a case study (Section~\ref{sec:res-case}).
We use three long-context benchmarks to evaluate the accuracy.
RULER~\cite{hsieh2024ruler} generates prompts of a given length for 13 tasks
in four categories, namely retrieval, multi-hop tracing, aggregation, and
question answering. Needle-in-a-haystack~\cite{kamradt2023niah} hides a single
fact in a long filler context and asks the model to recover it. We follow the
protocol of~\cite{yu2026jetfire}, with ten samples at each of 11 insertion
depths per context length, and report the exact match. We test RULER at 16K,
32K, 64K, and 128K tokens, and needle retrieval at 32K, 64K, and 128K tokens.
LongBench~\cite{bai2024longbench} is built from real documents. We report the
all 16 English tasks in six categories: single-document QA (NarrativeQA, Qasper,
MultiFieldQA-en), multi-document QA (HotpotQA, 2WikiMultihopQA, MuSiQue),
summarization (GovReport, QMSum, MultiNews), few-shot learning (TREC, TriviaQA,
SAMSum), synthetic tasks (PassageCount, PassageRetrieval-en), and code completion
(LCC, RepoBench-P), together with the average over the 16 tasks. All methods use greedy decoding.

For the performance, we measure the decoding throughput, i.e., the number of
tokens that a GPU generates per second over all requests of a batch. The
prompts have 32K, 64K, and 128K tokens and are taken from WikiText-2~\cite{merity2017pointer}, 
and every request generates 128 tokens. For every system, we increase the 
batch size from one to the largest batch size that runs under this limit. 
In the performance comparison, \tech selects the best configuration with its
performance model (Section~\ref{sec:adaptive}).
All performance results refer to the decoding phase. The prefill is orthogonal to our design.

\subsubsection{Systems for Comparison}
\label{sec:setup-cmp}

We compare \tech with representative systems from each class of
Table~\ref{tab:landscape}.

\noindent\textbf{vLLM.} vLLM~\cite{kwon2023vllm} represents standard
inference. It keeps the KV cache in BF16 and is our reference for both the
accuracy and the performance. We use version~0.32 with its default memory
limit.

\noindent\textbf{BitDecoding.} BitDecoding~\cite{du2025bitdecoding} represents
KV cache quantization. It keeps the whole KV cache in a low-bit format in GPU
memory and computes the attention directly on it. We test its 4-bit format,
which needs a similar amount of GPU memory as the draft cache of \tech-4.

\noindent\textbf{Quest.} Quest~\cite{tang2024quest} represents token
selection. For every token, it estimates which parts of the context are
important for the current query and computes the attention only on them. We
use the default configuration of its released implementation.

\noindent\textbf{InfiniGen.} InfiniGen~\cite{lee2024infinigen} represents
offloading with selective fetch. It offloads the KV cache to host memory and,
for every token, fetches only the part that it predicts to be important. We
use its default selection rule.

\noindent\textbf{JetFire.} JetFire~\cite{yu2026jetfire} keeps a low-bit KV
cache in GPU memory and a BF16 copy in host memory. For every token, it
corrects the low-bit attention on the CPU with the BF16 keys and values of the
256 most important tokens. We test its two recommended settings, K4V4 and
K3V2, where K$a$V$b$ denotes $a$-bit keys and $b$-bit values.

\noindent\textbf{Vanilla SD.} Vanilla speculative
decoding~\cite{leviathan2023fast,chen2023accelerating} drafts with a separate
small model. We run it in vLLM with Llama-3.2-1B as the draft model for
Llama-3.1-8B and Qwen3-0.6B for Qwen3-14B. 

\noindent\textbf{QuantSpec.} QuantSpec~\cite{tiwari2025quantspec} represents
self-speculative decoding. It drafts with the upper 4 bits of an 8-bit KV
cache and verifies with all 8 bits. Both parts stay in GPU memory.

The last two systems verify every drafted token against the complete KV
cache, so they preserve the accuracy of vLLM. 
In contrast, a lossy method can trade accuracy for speed and memory. We 
therefore compare the performance with the two speculative systems, which
preserve the accuracy of vLLM, and with JetFire and BitDecoding, which keep a
low-bit KV cache in GPU memory like \tech. We run every system with its
released implementation.\footnote{For vanilla speculative decoding in vLLM, we also
apply the fix described in Section~\ref{sec:bg:landscape}.}

\noindent\textbf{Variants of \tech.} To evaluate the two parts of the sparse
verification, we also test two variants of \tech. \emph{Draft only} accepts
all drafted tokens without verification. \emph{Drop top-$k$} verifies with the
same selected tokens as \tech-2, but it drops all other tokens instead of
reading them at draft precision.

\subsection{Comparison of Accuracy}
\label{sec:res-acc}

\begin{table*}[t]
  \caption{Accuracy on RULER, needle-in-a-haystack (NIAH), and LongBench. Light red cells are more than 1 and up to 10 points
  below BF16 of the same model, and dark red cells are more than 10 points below.}
  \label{tab:acc}
  \centering
  \footnotesize
  \setlength{\tabcolsep}{1.2pt}
  \begin{tabular*}{\textwidth}{@{\extracolsep{\fill}} l cccc ccc ccc ccc ccc ccc cc cc c@{}}
    \toprule
    & \multicolumn{4}{c}{RULER}
    & \multicolumn{3}{c}{NIAH}
    & \multicolumn{17}{c}{LongBench} \\
    \cmidrule(lr){2-5}\cmidrule(lr){6-8}\cmidrule(lr){9-25}
    & & & & & & &
    & \multicolumn{3}{c}{SQA} & \multicolumn{3}{c}{MQA} & \multicolumn{3}{c}{Summ.}
    & \multicolumn{3}{c}{Few-shot} & \multicolumn{2}{c}{Syn.} & \multicolumn{2}{c}{Code} & \\
    \cmidrule(lr){9-11}\cmidrule(lr){12-14}\cmidrule(lr){15-17}\cmidrule(lr){18-20}\cmidrule(lr){21-22}\cmidrule(lr){23-24}
    Method & 16K & 32K & 64K & 128K & 32K & 64K & 128K
    & NQA & QSP & MFQ & HQA & 2WM & MSQ & GVR & QMS & MN & TRC & TQA & SAM & PC & PR & LCC & RBP & Avg. \\
    \midrule
    \multicolumn{25}{l}{\emph{Llama-3.1-8B}} \\
    \baserow
    BF16 & 86.1 & 82.0 & 76.6 & 68.3
      & 100.0 & 100.0 & 98.2
      & 28.0 & 44.7 & 55.5 & 58.6 & 49.3 & 32.6 & 34.5 & 25.2 & 27.2 & 72.5 & 91.5 & 43.7 & 9.1 & 99.5 & 64.8 & 58.4 & 49.7 \\
    \midrule
    BitDecoding-4 & 85.3 & 82.1 & 76.5 & 69.4
      & 100.0 & 100.0 & 98.2
      & 28.1 & 44.7 & 55.8 & \lossA 57.4 & 49.3 & 32.6 & 34.8 & 25.5 & 26.8 & 73.0 & 92.0 & 43.9 & 10.0 & 99.5 & 64.9 & 58.9 & 49.8 \\
    Quest & \lossB 64.7 & \lossB 63.8 & \lossB 52.6 & \lossB 37.0
      & 99.1 & \lossA 94.5 & \lossB 59.1
      & 27.4 & \lossA 40.3 & \lossA 50.4 & \lossA 56.8 & \lossA 47.0 & 32.3 & \lossA 30.1 & \lossA 22.8 & 27.2 & \lossA 70.5 & \lossA 89.9 & \lossA 40.5 & 9.4 & \lossA 96.3 & \lossA 57.8 & \lossA 50.5 & \lossA 46.8 \\
    InfiniGen & \lossA 80.8 & \lossA 77.8 & \lossA 74.8 & \lossA 63.7
      & 100.0 & 100.0 & 99.1
      & 28.6 & \lossA 43.3 & 56.2 & \lossA 57.2 & 49.4 & 33.2 & 34.0 & 24.7 & 26.7 & 72.0 & 92.0 & 44.4 & 10.5 & 100.0 & \lossA 63.0 & 58.4 & 49.6 \\
    JetFire-K4V4 & 86.5 & 82.5 & 76.9 & 69.3
      & 100.0 & 100.0 & 98.2
      & 28.0 & 44.4 & 56.0 & 58.2 & 49.1 & 33.5 & 34.5 & 25.5 & 27.2 & 72.5 & 91.5 & 43.9 & 11.5 & 100.0 & 64.7 & 58.9 & 50.0 \\
    JetFire-K3V2 & 86.2 & 81.8 & 76.5 & 69.6
      & 100.0 & 100.0 & 98.2
      & 27.7 & 44.7 & 56.5 & 58.2 & 48.8 & 32.8 & 34.9 & 25.5 & 27.0 & 72.5 & 91.6 & 43.6 & 11.2 & 99.5 & 64.9 & 59.6 & 49.9 \\
    \midrule
    Draft only & 85.2 & \lossA 78.7 & \lossA 71.3 & \lossA 59.4
      & 99.1 & \lossA 98.2 & 98.2
      & \lossA 24.2 & \lossA 39.5 & \lossA 47.0 & \lossB 44.6 & \lossB 33.6 & \lossB 20.9 & \lossA 31.8 & \lossA 23.6 & 26.4 & \lossA 63.5 & \lossA 86.4 & 43.8 & \lossA 2.9 & \lossB 64.5 & \lossB 48.7 & \lossB 42.2 & \lossA 40.2 \\
    Drop top-$k$ & 85.5 & \lossA 80.9 & 75.7 & \lossA 65.7
      & 100.0 & 100.0 & 100.0
      & 31.4 & \lossA 43.1 & 54.7 & \lossA 56.1 & 50.0 & \lossA 27.6 & 34.2 & 25.0 & 26.6 & \lossA 70.0 & 92.3 & 44.1 & \lossA 7.5 & 99.5 & 66.2 & 59.9 & 49.3 \\
    \textbf{\tech-4} & 86.2 & 81.8 & 76.4 & 68.4
      & 100.0 & 100.0 & 98.2
      & 28.4 & 44.6 & 55.3 & 58.8 & 49.3 & 32.7 & 34.4 & 25.4 & 26.7 & 72.5 & 91.5 & 43.9 & 9.1 & 99.5 & 64.6 & 58.6 & 49.7 \\
    \textbf{\tech-2} & 86.3 & 81.6 & 77.1 & 68.9
      & 100.0 & 100.0 & 98.2
      & 28.2 & 44.2 & 55.7 & 58.8 & 49.6 & 32.7 & 34.8 & 25.6 & 27.0 & 72.5 & 91.5 & 44.0 & 9.1 & 100.0 & 64.5 & 58.6 & 49.8 \\
    \midrule
    \multicolumn{25}{l}{\emph{Qwen3-14B}} \\
    \baserow
    BF16 & 82.4 & 76.8 & 77.2 & 70.4
      & 99.1 & 99.1 & 100.0
      & 29.1 & 46.4 & 53.0 & 63.5 & 54.2 & 40.4 & 33.3 & 24.6 & 24.9 & 75.0 & 92.2 & 44.2 & 11.0 & 100.0 & 70.6 & 66.2 & 51.8 \\
    \midrule
    BitDecoding-4 & \lossA 81.2 & 76.7 & 76.8 & \lossA 69.1
      & 99.1 & 99.1 & 100.0
      & 29.2 & 45.9 & \lossA 51.7 & 62.9 & 54.3 & 40.7 & 32.7 & 24.5 & 24.6 & 75.5 & 92.3 & 43.8 & \lossA 7.5 & 100.0 & 70.1 & 66.5 & 51.4 \\
    Quest & \lossB 48.0 & \lossB 35.9 & \lossB 18.2 & \lossB 13.0
      & \lossB 31.8 & \lossB 1.8 & \lossB 13.6
      & \lossA 24.6 & \lossA 40.6 & \lossA 49.0 & \lossA 59.1 & \lossA 49.4 & \lossA 34.9 & \lossA 27.2 & 23.8 & 25.6 & \lossA 72.5 & \lossA 86.7 & \lossA 40.2 & \lossA 7.3 & \lossA 95.3 & \lossA 61.9 & \lossB 50.9 & \lossA 46.8 \\
    InfiniGen & \lossA 80.8 & 76.4 & \lossA 72.4 & \lossA 64.7
      & 99.1 & 99.1 & 100.0
      & \lossA 27.9 & \lossA 45.0 & \lossA 51.8 & 63.4 & 53.8 & 39.7 & 33.0 & 24.4 & 24.7 & 74.5 & 92.0 & 45.0 & \lossA 9.5 & 100.0 & \lossA 69.3 & \lossA 64.8 & 51.2 \\
    JetFire-K4V4 & \lossA 77.5 & \lossA 75.5 & \lossA 74.2 & \lossA 67.0
      & 99.1 & 99.1 & 100.0
      & \lossA 26.3 & \lossA 44.5 & 52.5 & \lossA 59.0 & \lossA 52.0 & \lossA 39.2 & \lossA 32.1 & 23.9 & 24.3 & \lossA 70.0 & \lossA 88.1 & \lossA 41.6 & 10.0 & 99.0 & \lossA 66.8 & \lossA 60.7 & \lossA 49.4 \\
    JetFire-K3V2 & \lossA 80.7 & 76.1 & \lossA 71.1 & \lossA 62.6
      & 100.0 & 99.1 & 100.0
      & \lossA 27.6 & 45.4 & 53.8 & \lossA 61.5 & 54.7 & 40.4 & 33.0 & 24.3 & 25.0 & 75.0 & 91.7 & 44.2 & \lossA 8.5 & 100.0 & 69.9 & \lossA 64.6 & 51.2 \\
    \midrule
    \textbf{\tech-4} & 82.2 & 76.8 & 76.8 & 69.8
      & 99.1 & 99.1 & 100.0
      & 29.3 & 46.2 & 53.1 & 63.5 & 54.0 & 40.1 & 33.3 & 24.4 & 24.9 & 75.0 & 92.0 & 44.4 & 10.0 & 100.0 & 70.4 & 66.1 & 51.7 \\
    \textbf{\tech-2} & 82.4 & 77.1 & 76.2 & 69.9
      & 99.1 & 99.1 & 100.0
      & 29.2 & 46.3 & 53.0 & 63.5 & 54.2 & 40.1 & 33.4 & 24.5 & 24.9 & 75.0 & 92.2 & 44.3 & 11.5 & 100.0 & 70.2 & 66.0 & 51.8 \\
    \bottomrule
  \end{tabular*}
\end{table*}

First, we verify that \tech preserves the accuracy of full-precision
inference. Table~\ref{tab:acc} lists the scores of Llama-3.1-8B and
Qwen3-14B. On RULER, \tech-4 and \tech-2 match BF16 at every context length
from 16K to 128K, with a difference of at most 0.6 points. On LongBench,
the average score of both variants is within 0.1 points of BF16, and no task
differs by more than 0.5 points. On Qwen3-14B, both variants stay within 1.0
point of BF16 on RULER at every context length and within 0.1 points on the
average LongBench score. On needle retrieval, both variants match BF16 at all three
context lengths on both models. \tech thus preserves the accuracy on both
synthetic and real long-context tasks.

Next, we compare with the lossy methods. BitDecoding-4 is close to BF16 on
both models. It loses at most 1.3 points on RULER and 0.4 points on the average
LongBench score.
Unlike BitDecoding, which keeps all tokens at low precision, Quest and
InfiniGen select a part of the tokens. They show the trade-off between the
accuracy and the amount of selected data. Quest selects 256 tokens 
for every query. It loses 21 to 32 points on RULER and 2.9 points on LongBench, 
and its needle retrieval drops to 59.1\% at 128K. Even with a budget of 2048
tokens, Quest still loses 11.8 points on RULER at 128K. InfiniGen selects the
tokens with a threshold, and it loses 2 to 5 points on RULER at every context
length, and up to 5.7 points on Qwen3-14B. JetFire keeps all tokens in the attention,
and it matches BF16 on Llama-3.1-8B. On Qwen3-14B, however, it loses up to 4.9
points on RULER with K4V4 and up to 7.8 points with K3V2, and K4V4 also loses
2.4 points on LongBench.

The two variants of \tech show where its accuracy comes from. Draft only
decodes with the draft bits and accepts every drafted token. Its accuracy drops
as the context grows: it loses 3.3 points on RULER at 32K and 8.9 points at
128K, and 9.5 points on LongBench. The draft bits alone are therefore not
sufficient. Drop top-$k$ verifies with the same selected tokens as \tech-2,
so the two rows differ only in the unselected tokens. It loses 2.6 points on
RULER at 128K, and on LongBench it loses 5.0 points on MuSiQue and 2.5 points
on TREC. In MuSiQue, an answer combines several passages, and the unselected
tokens together hold a large part of the attention weight. This matches the
analysis in Section~\ref{sec:sparse}. The error of dropping is proportional to
the total weight of the dropped tokens, whereas \tech keeps these tokens at
draft precision. These results show that neither the draft bits nor the selected 
tokens alone are sufficient, and that \tech needs both to match full-precision inference.

\subsection{Comparison of Decoding Throughput}
\label{sec:res-perf}

\begin{figure*}[t]
  \centering
  \includegraphics[width=\textwidth]{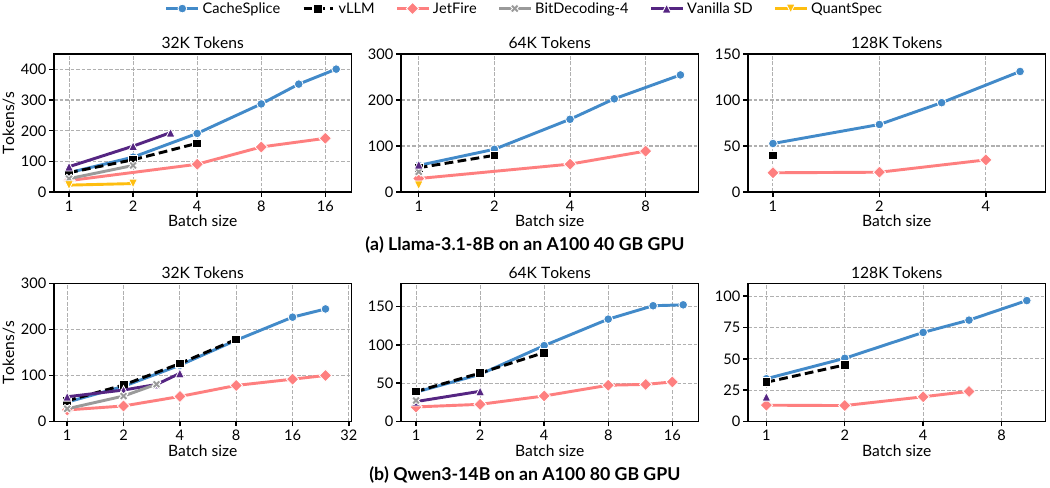}
  \vspace{-0.05in}
  \caption{Decoding throughput at 32K, 64K, and 128K tokens. Each curve ends at
  the largest batch size that the system admits under the same GPU memory
  limit. A system without a curve at a context length cannot serve a single
  request of that length.}
  \label{fig:throughput}
\end{figure*}

Next, we compare the decoding throughput with the systems that match the
accuracy of vLLM, as shown in Figure~\ref{fig:throughput}. We run Llama-3.1-8B
on the A100 40~GB GPUs, where the GPU memory limits the batch size the most,
and Qwen3-14B on the A100 80~GB GPUs. We first compare the systems at the same
batch size, and then compare their peak throughput.

For a single request of Llama-3.1-8B, \tech is as fast as vLLM at 32K, 
and 1.1$\times$ and 1.3$\times$ faster at 64K and 128K. The speedup grows with 
the context length and batch size. With four requests at 32K, \tech is
already 1.2$\times$ faster than vLLM. With only one or two requests at 32K, vanilla
speculative decoding is faster than \tech, but it runs out of memory with more than three
requests. QuantSpec drafts with 4 bits of the KV cache, 
but it does not compute on the packed bits, and one of its draft steps takes 
longer than a decoding step of vLLM. It is 2.8$\times$ and 3.6$\times$ slower 
than vLLM at 32K and 64K.

\noindent\textbf{Peak throughput.} With its default memory limit, vLLM admits
only 4, 2, and 1 requests of Llama-3.1-8B at 32K, 64K, and 128K. Under the same
limit, \tech admits 18, 11, and 5 requests. \tech improves the peak throughput 
over vLLM by 2.5$\times$, 3.2$\times$, and 3.3$\times$. This gain comes mainly
from serving more requests at once, and it grows with the context length,
since the KV cache limits the batch size of vLLM more at longer contexts. In contrast, the 
speculative systems admit fewer requests than vLLM. The draft model of vanilla speculative decoding
adds its own KV cache, and QuantSpec keeps 8 bits of every key and value in 
GPU memory. None of them serves a 128K request on a 40~GB GPU. 
On Qwen3-14B, 
\tech admits 3 to 5$\times$ more requests than vLLM and improves the peak 
throughput by 1.4$\times$, 1.7$\times$, and 2.1$\times$ at 32K, 64K, and 128K.

Like \tech, JetFire keeps a low-bit KV cache in GPU memory and refines only
the important tokens, which it selects with the low-bit attention. However, 
JetFire refines every generated token on the CPU, with a BF16 copy of the 
KV cache in host memory.
\tech refines once per round of $\gamma$ drafted tokens on the GPU, and it
fetches only the residual bits of the selected tokens and splices them onto the
draft bits already in GPU memory. As a result, JetFire is slower than vLLM at the same batch size. 
On Llama-3.1-8B, \tech is 1.7 to 2.5$\times$ faster than JetFire at the same
batch size, and its peak throughput is 2.3$\times$, 2.9$\times$, and
3.8$\times$ higher at 32K, 64K, and 128K. On Qwen3-14B, the gap is even larger:
\tech is 1.7 to 4.0$\times$ faster at the same batch size, and its peak
throughput is 2.4$\times$, 2.9$\times$, and 4.0$\times$ higher. \tech also needs much less host memory than
JetFire (Section~\ref{sec:res-mem}).

\subsection{Memory Usage}
\label{sec:res-mem}

\begin{table}[h]
  \caption{GPU and host memory (GiB) for the KV cache of one Llama-3.1-8B
  request at 128K tokens.}
  \label{tab:memory}
  \centering
  \footnotesize
  \setlength{\tabcolsep}{2pt}
  \begin{tabular*}{\columnwidth}{@{\extracolsep{\fill}} l cccccc @{}}
    \toprule
    & vLLM & Vanilla SD & QuantSpec & JetFire & \textbf{Ours-4} & \textbf{Ours-2} \\
    \midrule
    GPU & 16.0 & 20.0 & 8.0 & 4.2 & 4.7 & 2.9 \\
    Host & 0 & 0 & 0 & 16.0 & 4.0 & 6.0 \\\midrule
    Total & 16.0 & 20.0 & 8.0 & 20.2 & 8.7 & 8.9 \\
    \bottomrule
  \end{tabular*}
\end{table}

Finally, we compare the memory usage. Table~\ref{tab:memory} lists the GPU
and host memory for the KV cache of one Llama-3.1-8B request at 128K tokens. For
\tech, it also includes the buffers for the sparse verification.
In GPU memory, \tech-2 keeps only 2 bits of each key and value, and in total 
it only needs 5.5$\times$ less GPU memory than vLLM, and \tech-4 needs 
3.4$\times$ less. This is why \tech admits more requests in Figure~\ref{fig:throughput}. 
The speculative systems need as much GPU memory as vLLM or more: 
the draft model of vanilla speculative decoding adds 25\% for its own KV cache, and QuantSpec still 
keeps half of the BF16 KV cache.
The total memory shows a second advantage of split quantization. \tech stores
each key and value only once, in 8 bits that are divided between GPU memory
and host memory. Its total memory per request is thus half of that of
vLLM. In contrast, JetFire keeps a BF16 copy in host memory in addition to the
low-bit KV cache in GPU memory.
Together with Figure~\ref{fig:throughput}, these results show that the systems
that match the speed of \tech at small batch sizes need much more GPU memory, and the systems
that need as little GPU memory as \tech are much slower. \tech is the only
system that achieves high accuracy, low GPU memory, and high speed at the same
time.

\subsection{Case Study: Mixture-of-Experts Model}
\label{sec:res-case}

Qwen3-30B-A3B is a mixture-of-experts model with 30B parameters, of which 3B
are active for a token. Its BF16 weights take 57~GiB, so on an A100 80~GB GPU 
vLLM admits only 4, 2, and 1 requests at 32K, 64K, and 128K. 
\tech admits 10 to 11, 7, and 4 requests, and it improves the peak throughput 
over vLLM by 1.3$\times$, 1.5$\times$, and 1.7$\times$. The improvement is 
smaller than for the dense models, since the weights take a larger part of a 
decoding step. A decoding step of a mixture-of-experts model reads only the 
weights of the experts that its tokens are routed to. 
When a step processes more tokens, the tokens are routed to more
experts, and the step reads more weights. For a single request, the
verification thus reads more weights than a decoding step of vLLM, and \tech is
1.2$\times$ slower than vLLM at 32K. With a longer context, the KV cache takes
a larger part of a decoding step again. \tech is as fast as vLLM for a single
request at 128K, and its improvement in the peak throughput grows from
1.3$\times$ at 32K to 1.7$\times$ at 128K. This shows that \tech also
benefits mixture-of-experts models, and the benefit grows with the context
length.

\section{Conclusion}
\label{sec:conc}
Long-context LLM inference is limited by the KV cache, which takes most of the
GPU memory and has to be read for every generated token. In this paper, we
present \tech, an adaptive self-speculative inference framework for long
contexts. We propose split quantization, which keeps only a few draft bits of
the KV cache in GPU memory and offloads the residual bits to host memory. The
draft thus reuses a part of the KV cache. We further introduce sparse verification, 
which exploits the sparsity of attention and splices back only a small part 
of the residual bits. To further improve the computational efficiency, 
we design a tensor-core-friendly data layout and fused attention kernels that 
compute directly on the packed bits. Finally, \tech selects the best quantization 
method and inference configuration according to the hardware, the model, and the 
batch size. On A100 systems, \tech reduces the KV cache in GPU memory by up to 
5.5$\times$ and improves the decoding throughput by up to 3.3$\times$ over vLLM, 
while matching the accuracy of full-precision inference.

\section*{Acknowledgment}
This material is based upon work supported in part by the National Science Foundation
under Grant No.~2047120.
This research used resources of the National Energy
Research Scientific Computing Center (NERSC), a U.S.~Department of Energy (DOE)
Office of Science User Facility, operated under Contract No.~DE-AC02-05CH11231
using NERSC awards DDR-ERCAP0034262, ALCC-ERCAP0034775, ALCC-ERCAP0042347.

\bibliographystyle{ACM-Reference-Format}
\bibliography{./bib/cite}

@inproceedings{kwon2023vllm,
  title={Efficient memory management for large language model serving with pagedattention},
  author={Kwon, Woosuk and Li, Zhuohan and Zhuang, Siyuan and Sheng, Ying and Zheng, Lianmin and Yu, Cody Hao and Gonzalez, Joseph and Zhang, Hao and Stoica, Ion},
  booktitle={Proceedings of the 29th symposium on operating systems principles},
  pages={611--626},
  year={2023}
}

@inproceedings{zheng2024sglang,
  title={Sglang: Efficient execution of structured language model programs},
  author={Zheng, Lianmin and Yin, Liangsheng and Xie, Zhiqiang and Sun, Chuyue and Huang, Jeff and Yu, Cody H and Cao, Shiyi and Kozyrakis, Christos and Stoica, Ion and Gonzalez, Joseph E and others},
  journal={Advances in neural information processing systems},
  volume={37},
  pages={62557--62583},
  year={2024}
}

@article{grattafiori2024llama3,
  title={The llama 3 herd of models},
  author={Grattafiori, Aaron and Dubey, Abhimanyu and Jauhri, Abhinav and Pandey, Abhinav and Kadian, Abhishek and Al-Dahle, Ahmad and Letman, Aiesha and Mathur, Akhil and Schelten, Alan and Vaughan, Alex and others},
  journal={arXiv preprint arXiv:2407.21783},
  year={2024}
}

@inproceedings{sheng2023flexgen,
  title={Flexgen: High-throughput generative inference of large language models with a single gpu},
  author={Sheng, Ying and Zheng, Lianmin and Yuan, Binhang and Li, Zhuohan and Ryabinin, Max and Chen, Beidi and Liang, Percy and R{\'e}, Christopher and Stoica, Ion and Zhang, Ce},
  booktitle={International Conference on Machine Learning},
  pages={31094--31116},
  year={2023},
  organization={PMLR}
}

@inproceedings{lee2024infinigen,
  title={$\{$InfiniGen$\}$: Efficient generative inference of large language models with dynamic $\{$KV$\}$ cache management},
  author={Lee, Wonbeom and Lee, Jungi and Seo, Junghwan and Sim, Jaewoong},
  booktitle={18th USENIX symposium on operating systems design and implementation (OSDI 24)},
  pages={155--172},
  year={2024}
}

@inproceedings{jie2025specache,
  author = {Jie, Shibo and Tang, Yehui and Han, Kai and Deng, Zhi-Hong and Han, Jing},
  title = {SpeCache: speculative key-value caching for efficient generation of LLMs},
  year = {2025},
  publisher = {JMLR.org},
  booktitle = {Proceedings of the 42nd International Conference on Machine Learning},
  articleno = {1097},
  numpages = {12},
  location = {Vancouver, Canada},
  series = {ICML'25}
}

@inproceedings{liu2024kivi,
  author = {Liu, Zirui and Yuan, Jiayi and Jin, Hongye and Zhong, Shaochen (Henry) and Xu, Zhaozhuo and Braverman, Vladimir and Chen, Beidi and Hu, Xia},
  title = {KIVI: a tuning-free asymmetric 2bit quantization for KV cache},
  year = {2024},
  publisher = {JMLR.org},
  booktitle = {Proceedings of the 41st International Conference on Machine Learning},
  articleno = {1311},
  numpages = {13},
  location = {Vienna, Austria},
  series = {ICML'24}
}

@inproceedings{hooper2024kvquant,
  title={Kvquant: Towards 10 million context length llm inference with kv cache quantization},
  author={Hooper, Coleman and Kim, Sehoon and Mohammadzadeh, Hiva and Mahoney, Michael W and Shao, Yakun S and Keutzer, Kurt and Gholami, Amir},
  journal={Advances in Neural Information Processing Systems},
  volume={37},
  pages={1270--1303},
  year={2024}
}

@article{cheng2026dspark,
  title={DSpark: Confidence-Scheduled Speculative Decoding with Semi-Autoregressive Generation},
  author={Cheng, Xin and Yu, Xingkai and Shao, Chenze and Li, Jiashi and Xiong, Yunfan and Qian, Yi and Zhu, Jiaqi and Ma, Shirong and Zhang, Xiaokang and Ye, Jiasheng and others},
  journal={arXiv preprint arXiv:2607.05147},
  year={2026}
}

@article{zhang2023h2o,
  title={H2o: Heavy-hitter oracle for efficient generative inference of large language models},
  author={Zhang, Zhenyu and Sheng, Ying and Zhou, Tianyi and Chen, Tianlong and Zheng, Lianmin and Cai, Ruisi and Song, Zhao and Tian, Yuandong and R{\'e}, Christopher and Barrett, Clark and others},
  journal={Advances in neural information processing systems},
  volume={36},
  pages={34661--34710},
  year={2023}
}

@inproceedings{li2024snapkv,
  title={Snapkv: Llm knows what you are looking for before generation},
  author={Li, Yuhong and Huang, Yingbing and Yang, Bowen and Venkitesh, Bharat and Locatelli, Acyr and Ye, Hanchen and Cai, Tianle and Lewis, Patrick and Chen, Deming},
  journal={Advances in Neural Information Processing Systems},
  volume={37},
  pages={22947--22970},
  year={2024}
}

@inproceedings{tang2024quest,
  author = {Tang, Jiaming and Zhao, Yilong and Zhu, Kan and Xiao, Guangxuan and Kasikci, Baris and Han, Song},
  title = {QUEST: query-aware sparsity for efficient long-context LLM inference},
  year = {2024},
  publisher = {JMLR.org},
  booktitle = {Proceedings of the 41st International Conference on Machine Learning},
  articleno = {1955},
  numpages = {11},
  location = {Vienna, Austria},
  series = {ICML'24}
}

@inproceedings{leviathan2023fast,
  author = {Leviathan, Yaniv and Kalman, Matan and Matias, Yossi},
  title = {Fast inference from transformers via speculative decoding},
  year = {2023},
  publisher = {JMLR.org},
  booktitle = {Proceedings of the 40th International Conference on Machine Learning},
  articleno = {795},
  numpages = {13},
  location = {Honolulu, Hawaii, USA},
  series = {ICML'23}
}

@article{chen2023accelerating,
  title={Accelerating large language model decoding with speculative sampling},
  author={Chen, Charlie and Borgeaud, Sebastian and Irving, Geoffrey and Lespiau, Jean-Baptiste and Sifre, Laurent and Jumper, John},
  journal={arXiv preprint arXiv:2302.01318},
  year={2023}
}

@inproceedings{li2024eagle,
  author = {Li, Yuhui and Wei, Fangyun and Zhang, Chao and Zhang, Hongyang},
  title = {EAGLE: speculative sampling requires rethinking feature uncertainty},
  year = {2024},
  publisher = {JMLR.org},
  booktitle = {Proceedings of the 41st International Conference on Machine Learning},
  articleno = {1162},
  numpages = {14},
  location = {Vienna, Austria},
  series = {ICML'24}
}

@inproceedings{li2024eagle2,
  title={Eagle-2: Faster inference of language models with dynamic draft trees},
  author={Li, Yuhui and Wei, Fangyun and Zhang, Chao and Zhang, Hongyang},
  booktitle={Proceedings of the 2024 conference on empirical methods in natural language processing},
  pages={7421--7432},
  year={2024}
}

@article{li2025eagle3,
  title={Eagle-3: Scaling up inference acceleration of large language models via training-time test},
  author={Li, Yuhui and Wei, Fangyun and Zhang, Chao and Zhang, Hongyang},
  journal={Advances in Neural Information Processing Systems},
  volume={38},
  pages={136737--136756},
  year={2026}
}

@inproceedings{abramovich2026speedbench,
  title={{SPEED-Bench}: A Unified and Diverse Benchmark for Speculative Decoding},
  author={Abramovich, Talor and Ashkenazi, Maor and Putterman, Izzy and Chislett, Benjamin and Mitra, Tiyasa and Rouhani, Bita Darvish and Zilberstein, Ran and Geifman, Yonatan},
  booktitle={Proceedings of the 43rd International Conference on Machine Learning (ICML)},
  year={2026}
}

@inproceedings{zhang2024draftverify,
  title={Draft\& verify: Lossless large language model acceleration via self-speculative decoding},
  author={Zhang, Jun and Wang, Jue and Li, Huan and Shou, Lidan and Chen, Ke and Chen, Gang and Mehrotra, Sharad},
  booktitle={Proceedings of the 62nd Annual Meeting of the Association for Computational Linguistics (Volume 1: Long Papers)},
  pages={11263--11282},
  year={2024}
}

@inproceedings{elhoushi2024layerskip,
  title={Layerskip: Enabling early exit inference and self-speculative decoding},
  author={Elhoushi, Mostafa and Shrivastava, Akshat and Liskovich, Diana and Hosmer, Basil and Wasti, Bram and Lai, Liangzhen and Mahmoud, Anas and Acun, Bilge and Agarwal, Saurabh and Roman, Ahmed and others},
  booktitle={Proceedings of the 62nd Annual Meeting of the Association for Computational Linguistics (Volume 1: Long Papers)},
  pages={12622--12642},
  year={2024}
}

@inproceedings{sun2024triforce,
  title={Triforce: Lossless acceleration of long sequence generation with hierarchical speculative decoding},
  author={Sun, Hanshi and Chen, Zhuoming and Yang, Xinyu and Tian, Yuandong and Chen, Beidi},
  journal={arXiv preprint arXiv:2404.11912},
  year={2024}
}

@inproceedings{sadhukhan2025magicdec,
  title={Magicdec: Breaking the latency-throughput tradeoff for long context generation with speculative decoding},
  author={Sadhukhan, Ranajoy and Chen, Jian and Chen, Zhuoming and Tiwari, Vashisth and Lai, Ruihang and Shi, Jinyuan and Yen, Ian and May, Avner and Chen, Tianqi and Chen, Beidi},
  booktitle={International Conference on Learning Representations},
  volume={2025},
  pages={6835--6850},
  year={2025}
}

@inproceedings{tiwari2025quantspec,
  author = {Tiwari, Rishabh and Xi, Haocheng and Tomar, Aditya and Hooper, Coleman and Kim, Sehoon and Horton, Maxwell and Najibi, Mahyar and Mahoney, Michael W. and Keutzer, Kurt and Gholami, Amir},
  title = {QuantSpec: self-speculative decoding with hierarchical quantized KV cache},
  year = {2025},
  publisher = {JMLR.org},
  booktitle = {Proceedings of the 42nd International Conference on Machine Learning},
  articleno = {2368},
  numpages = {19},
  location = {Vancouver, Canada},
  series = {ICML'25}
}

@article{yao2026vericache,
  title={VeriCache: Turning Lossy KV Cache into Lossless LLM Inference},
  author={Yao, Jiayi and Shen, Samuel and Du, Kuntai and Feng, Shaoting and Seo, Dongjoo and Zhang, Rui and Huang, Yuyang and Liu, Yuhan and Lu, Shan and Jiang, Junchen},
  journal={arXiv preprint arXiv:2605.17613},
  year={2026}
}

@article{li2026specstream,
  title={Resource-Efficient Speculative Decoding for Long-Context LLM Serving},
  author={Li, Fei and Liu, Song and Nie, Shiqiang and Wang, Jinyu and Wu, Weiguo},
  journal={arXiv preprint arXiv:2609.33184},
  year={2026}
}

@inproceedings{yu2026jetfire,
  title={JetFire: Approximate-then-Correct Attention on Hybrid Memory for Long-Context LLM Inference},
  author={Yu, Feng and Tan, Hongshi and Chen, Yao and Alonso, Gustavo and Wong, Weng-Fai and He, Bingsheng},
  booktitle={Proceedings of the 2026 ACM SIGOPS Annual Technical Conference},
  pages={504--518},
  year={2026}
}

@inproceedings{hsieh2024ruler,
  title={RULER: What's the real context size of your long-context language models?},
  author={Hsieh, Cheng-Ping and Sun, Simeng and Kriman, Samuel and Acharya, Shantanu and Rekesh, Dima and Jia, Fei and Zhang, Yang and Ginsburg, Boris},
  journal={arXiv preprint arXiv:2404.06654},
  year={2024}
}

@article{dao2023flashattention2,
  title={Flashattention-2: Faster attention with better parallelism and work partitioning},
  author={Dao, Tri},
  booktitle={International Conference on Learning Representations},
  volume={2024},
  pages={35549--35562},
  year={2024}
}

@inproceedings{vaswani2017attention,
  title={Attention is all you need},
  author={Vaswani, Ashish and Shazeer, Noam and Parmar, Niki and Uszkoreit, Jakob and Jones, Llion and Gomez, Aidan N and Kaiser, {\L}ukasz and Polosukhin, Illia},
  journal={Advances in neural information processing systems},
  volume={30},
  year={2017}
}

@inproceedings{jimenez2024swebench,
  title={Swe-bench: Can language models resolve real-world github issues?},
  author={Jimenez, Carlos E and Yang, John and Wettig, Alexander and Yao, Shunyu and Pei, Kexin and Press, Ofir and Narasimhan, Karthik},
  booktitle={International Conference on Learning Representations},
  volume={2024},
  pages={54107--54157},
  year={2024}
}

@inproceedings{yao2023react,
  title={React: Synergizing reasoning and acting in language models},
  author={Yao, Shunyu and Zhao, Jeffrey and Yu, Dian and Du, Nan and Shafran, Izhak and Narasimhan, Karthik and Cao, Yuan},
  journal={arXiv preprint arXiv:2210.03629},
  year={2022}
}

@article{boiko2023autonomous,
  title={Autonomous chemical research with large language models},
  author={Boiko, Daniil A. and MacKnight, Robert and Kline, Ben and Gomes, Gabe},
  journal={Nature},
  volume={624},
  number={7992},
  pages={570--578},
  year={2023}
}

@article{chintalapati2026condensation,
  title={Evaluating Memory Condensation Strategies for Coding Agents in Data-Driven Scientific Discovery},
  author={Chintalapati, Renuka and Raskar, Sid and Acharya, Anurag and Willard, Jared and Emami, Patrick and Horawalavithana, Sameera},
  journal={arXiv preprint arXiv:2605.18854},
  year={2026}
}

@inproceedings{bai2024longbench,
  title={Longbench: A bilingual, multitask benchmark for long context understanding},
  author={Bai, Yushi and Lv, Xin and Zhang, Jiajie and Lyu, Hongchang and Tang, Jiankai and Huang, Zhidian and Du, Zhengxiao and Liu, Xiao and Zeng, Aohan and Hou, Lei and others},
  booktitle={Proceedings of the 62nd annual meeting of the association for computational linguistics (volume 1: Long papers)},
  pages={3119--3137},
  year={2024}
}

@article{ashkboos2024quarot,
  title={Quarot: Outlier-free 4-bit inference in rotated llms},
  author={Ashkboos, Saleh and Mohtashami, Amirkeivan and Croci, Maximilian L and Li, Bo and Cameron, Pashmina and Jaggi, Martin and Alistarh, Dan and Hoefler, Torsten and Hensman, James},
  journal={Advances in Neural Information Processing Systems},
  volume={37},
  pages={100213--100240},
  year={2024}
}

@inproceedings{tseng2024quipsharp,
  title={Quip\#: Even better llm quantization with hadamard incoherence and lattice codebooks},
  author={Tseng, Albert and Chee, Jerry and Sun, Qingyao and Kuleshov, Volodymyr and De Sa, Christopher},
  journal={Proceedings of machine learning research},
  volume={235},
  pages={48630},
  year={2024}
}

@misc{perlmutter,
  author       = {NERSC},
  title        = {Perlmutter System Architecture},
  howpublished = {\url{https://docs.nersc.gov/systems/perlmutter/architecture/}}
}

@article{yang2025qwen3,
  title={Qwen3 technical report},
  author={Yang, An and Li, Anfeng and Yang, Baosong and Zhang, Beichen and Hui, Binyuan and Zheng, Bo and Yu, Bowen and Gao, Chang and Huang, Chengen and Lv, Chenxu and others},
  journal={arXiv preprint arXiv:2505.09388},
  year={2025}
}

@inproceedings{merity2017pointer,
  title={Pointer sentinel mixture models},
  author={Merity, Stephen and Xiong, Caiming and Bradbury, James and Socher, Richard},
  journal={arXiv preprint arXiv:1609.07843},
  year={2016}
}

@article{du2025bitdecoding,
  title={Bitdecoding: Unlocking tensor cores for long-context llms with low-bit kv cache},
  author={Du, Dayou and Cao, Shijie and Cheng, Jianyi and Mai, Luo and Cao, Ting and Yang, Mao},
  booktitle={2026 IEEE International Symposium on High Performance Computer Architecture (HPCA)},
  pages={1--13},
  year={2026},
  organization={IEEE}
}

@article{zhao2025sparsespec,
  title={Accelerating large-scale reasoning model inference with sparse self-speculative decoding},
  author={Zhao, Yilong and Tang, Jiaming and Zhu, Kan and Ye, Zihao and Chang, Chi-Chih and Lin, Chaofan and Park, Jongseok and Xiao, Guangxuan and Abdelfattah, Mohamed S and Gao, Mingyu and others},
  booktitle={Ninth Conference on Machine Learning and Systems},
  year={2026}
}

@misc{kamradt2023niah,
  author       = {Kamradt, Greg},
  title        = {Needle In A Haystack: Pressure Testing {LLMs}},
  year         = {2023},
  howpublished = {\url{https://github.com/gkamradt/LLMTest_NeedleInAHaystack}}
}

@inproceedings{pope2023efficiently,
  title={Efficiently scaling transformer inference},
  author={Pope, Reiner and Douglas, Sholto and Chowdhery, Aakanksha and Devlin, Jacob and Bradbury, James and Levskaya, Anselm and Heek, Jonathan and Xiao, Kefan and Agrawal, Shivani and Dean, Jeff},
  journal={arXiv preprint arXiv:2211.05102},
  year={2022}
}

@article{li2025kvsurvey,
  title={A survey on large language model acceleration based on kv cache management},
  author={Li, Haoyang and Li, Yiming and Tian, Anxin and Tang, Tianhao and Xu, Zhanchao and Chen, Xuejia and Hu, Nicole and Dong, Wei and Li, Qing and Chen, Lei},
  journal={arXiv preprint arXiv:2412.19442},
  year={2024}
}

@inproceedings{luo2026directkv,
  title={No Buffer, No Bottleneck: Efficient $\{$Zero-Copy$\}$$\{$KV$\}$ Cache Offloading for $\{$Long-Context$\}$$\{$LLMs$\}$},
  author={Luo, Shutian and Shen, Haiying},
  booktitle={20th USENIX Symposium on Operating Systems Design and Implementation (OSDI 26)},
  pages={39--54},
  year={2026}
}

@article{jiang2024neo,
  title={Neo: Saving gpu memory crisis with cpu offloading for online llm inference},
  author={Jiang, Xuanlin and Zhou, Yang and Cao, Shiyi and Stoica, Ion and Yu, Minlan},
  journal={arXiv preprint arXiv:2411.01142},
  year={2024}
}

@article{luo2025headinfer,
  title={Headinfer: Memory-efficient llm inference by head-wise offloading},
  author={Luo, Cheng and Cai, Zefan and Sun, Hanshi and Xiao, Jinqi and Yuan, Bo and Xiao, Wen and Hu, Junjie and Zhao, Jiawei and Chen, Beidi and Anandkumar, Anima},
  journal={arXiv preprint arXiv:2502.12574},
  year={2025}
}

@inproceedings{lee2026dustin,
  title={Dustin: Draft-Augmented Sparse Verification for Efficient Long-Context Generation with Speculative Decoding},
  author={Lee, WenHung and Chen, Jian-Jia and Lin, Xiaolin and Wang, Pei-Shuo and Chang, Chi-Chih and Yang, Chun-Che and Huang, Ning-Chi and Zhang, Grace Li and Wu, Kai-Chiang},
  booktitle={International Conference on Machine Learning},
  year={2026}
}

@misc{weifanjiang2026dspark,
  title={llama3.1-8b-it.speculators.dspark},
  author={{weifanjiang}},
  year={2026},
  howpublished = {\url{https://huggingface.co/weifanjiang/llama3.1-8b-it.speculators.dspark}}
}

\end{document}